\documentclass[submission,creativecommons,noncommercial]{eptcs}
\providecommand{\event}{Express/SOS 20026} 

\usepackage{iftex}

\ifpdf
  \usepackage{underscore}         
  \usepackage[T1]{fontenc}        
\else
  \usepackage{breakurl}           
\fi
 
\usepackage{amsmath,amsfonts,amsthm, amssymb,bm}
\usepackage{mathtools}
\usepackage{prftree}
\usepackage{xspace}
\usepackage{nameref}
\usepackage{hyperref}
\usepackage{xifthen}
\usepackage{mathpartir}

\usepackage{macros}

\usepackage{tikz}
\usetikzlibrary{shapes}
\usetikzlibrary{calc}
\usetikzlibrary{positioning}

\newtheorem{thm}{Theorem}
\newtheorem{lm}[thm]{Lemma}

\theoremstyle{definition}
\newtheorem{df}[thm]{Definition}

\newtheorem{rem}[thm]{Remark}

\NewDocumentCommand{\0}{}{\allowbreak}

\title{Weighted Barbed Congruence}
\author{Iwan Quémerais
\institute{ENS de Lyon\\ Lyon, France}
\institute{Università di Bologna\\ Bologna, Italy}
\email{iwan.quemerais@ens-lyon.fr}
}
\def\titlerunning{Weighted Barbed Congruence}
\def\authorrunning{I. Quémerais}
\begin{document}
\maketitle

\begin{abstract}
In concurrent languages, a common way of defining the reference
behavioural equivalence is barbed congruence, as the context closure
of barbed bisimilarity.  In barbed bisimilarity, a bisimulation game
is played on reductions and the only observables are the barbs
indicating the possibility of emitting an output at a given name. To
reason about barbed congruence one however looks for direct
characterisations, without quantification over contexts. In common
process calculi such as plain CCS or $\pi$-calculus, or their
asynchronous variants, these characterisations yield the familiar
labeled bisimilarity.

In calculi where processes have finite size, when abstracting from internal reductions, and therefore
adopting weak forms of behavioural equivalence, these characterizations
of barbed congruence as bisimilarity are proved on restricted classes
of processes, usually image-finite processes.
The question of whether
barbed congruence coincides with labeled bisimilarity has remained
long open, and then solved by Fournet and Gonthier on asynchronous calculi. 
Their proof is clever but also long and complex; indeed up to now it has not
been replicated in other calculi, as far as we know. 

This paper  proposes the use of \emph{weighted
  barbs} in place of  ordinary barbs.
This refinement allows for simpler comparisons with labeled bisimilarities
while resulting in the same barbed congruence.
We consider four such refinements, for
asynchronous and synchronous process calculi, in CCS and $\pi$-calculus. 
\end{abstract}

\section{Introduction}
\label{sec:intro}

In programming language semantics, the reference behavioural
equivalence is usually contextually defined, exploiting a notion of success.
In  a sequential setting, the success predicate is usually inductive,
yielding  the so-called Morris-style contextual
equivalence.
In a concurrent  setting, success is often defined coinductively
using (the context closure of) barbed bisimilarity, called \emph{barbed
  congruence} \cite{Milner-1992,DBLP:books/daglib/0067019}.
Contextually-defined relations are hard to handle because of the
heavy quantification over all contexts.
Hence one looks for direct characterizations, using  labelled
transition systems. For Morris-style contextual equivalence,
 one usually thus obtain  trace equivalence.
For barbed congruence one usually obtains ordinary (strong) bisimilarity.

For concrete applications, it is important to abstract from internal
process reductions, and therefore adopting  weak forms of barbed
congruence and bisimilarity. In $\pi$-calculus, the usual method to
prove characterization of barbed congruence as bisimilarity is
to use a stratification of the bisimilarity and show that each layer
includes barbed congruence \cite{1980,Sangiorgi-2001-book}.
However, bisimilarity only
coincides with the intersection of its stratifications on a restricted class of processes, such as
the image-finite processes.
It is not a limitation for strong bisimilarity as all processes of finite size are image-finite
under strong transitions, 
this is not the case for weak transitions, hence with this method the characterization
of barbed congruence as weak bisimilarity can only be shown on image-finite processes.

In paradigmatical process calculi such as $\pi$-calculus and
asynchronous $\pi$-calculus \cite{Sangiorgi-2001-book}, without infinitary features such as
infinite sums \cite{Sangiorgi-2001} or infinite recursive definitions (e.g. \cite{Deng-2007}), 
the question of whether, in the weak case, 
 barbed congruence coincides with 
labeled bisimilarity 
on the whole language has been long open. 
The question was settled by Fournet and Gonthier~\cite{Fournet-2005} for asynchronous calculi.
However, their proof, though very clever, is long and complex; indeed it has not been
replicated for any other calculi, as far as we know. Moreover, their proof relies on an encoding
of the integers, therefore the proof cannot directly apply to languages that do
not have such expressive power like asynchronous CCS \cite{1980}.

In this paper, we propose an alternative to the usual barbs, namely 
\emph{weighted barbs}.
In the usual definition, a process $\proc$ has barb at $\hon$, written $\barb{\proc}{\hon}$,
when $\proc$ is capable of emitting an output at $\hon$, i.e., for
asynchronous CCS we have  $\proc \Rightarrow \equiv\outc{\hon} | \procB$,
for some $Q$, where $\equiv$ designates the structural congruence.
Weighted barbs allow us to test the multiplicity of the
barbs, for example $\wbarb{\proc}{\hon}{3}$ holds if $\proc
\Rightarrow \equiv \outc{\hon} |\outc{\hon} | \outc{\hon}|\procB$ for some $Q$. In other words, we
view barbs as a multiset rather than a plain set.
We show that the modification of the notion of barb 
does not affect 
the resulting barbed congruence.
However, we show that the additional observational power
can be used to obtain an easier and more robust method
to prove coincidence with labeled  bisimilarity.

Observing the multiplicity of actions in concurrency usually brings into the realm of true-concurrency semantics;
however, in an asynchronous setting in which output particles have no continuations, observing barb multisets
does not conflict with the interleaving semantics.
In synchronous calculi, in contrast, 
we cannot use the above definition for weighted barbs. For example it would distinguish
the terms $\outc{\hon} | \outc{\hon}$ and $\outc{\hon}.\outc{\hon}$,
which are bisimilar. 
For these calculi, we propose a different refinement of barbs:
we allow communication of natural numbers along the names used to produce
barbs, and
we observe such natural numbers.

In order to prove characterizations of barbed congruence as bisimilarity
we will build universal distinguishing contexts,
meaning contexts that can simulate any bisimulation game for a certain class of processes;
we then show that if two processes are barbed bisimilar under a certain universal distinguishing context then they are bisimilar.
Using the weighted barbs, these universal distinguishing contexts will be able
to track the depth at which the corresponding bisimulation game is played
(and thus force synchronization between the two processes during the barbed-bisimulation game)
as well as which actions each context is allowing in the bisimulation game.

We showcase our proof method on different process calculi, both asynchronous and synchronous.
We start by the simple language of \emph{asynchronous CCS} where a very concise process is able
to play the role of universal distinguishing observer. Then we show how the method is adapted
to synchronous calculi by considering \emph{synchronous CCS with value-passing}.
Then we show how the method can handle the creation of new names during the execution by considering the \emph{asynchronous $\pi$-calculus}.
And finally we show how both adaptations can be combined by considering the \emph{synchronous $\pi$-calculus}.

\section{Preliminary notions}
\label{sec:prelim}

In this paper we consider different process calculi. Processes will be ranged over by $\proc,\procB,\procC,\dots$;
these processes manipulate names (or channel names) in the countable set $\Nho =\{\hon,\honB,\dots,\hof,\hofB,\dots,\hov,\hovB,\dots,\hoc,\hocB,$ $\dots\}$.
We use the notations $\fnames{\proc}$ to denote the set of free names of $\proc$, and write $\fnames{\proc,\procB}$ for the union of $\fnames{\proc}$ and $\fnames{\procB}$.
Each calculus uses a countable set of actions $\Act = \{ \act,\actB,\actC,\dots \}$ for its transition semantics.
In some of the calculi we consider the processes also manipulate natural numbers, ranged over by $\nat,\natB,\dots,\ind,\indB,\dots$.
We present all these calculi here as they have many similarities. In later sections only one calculus will be considered in each section so that
the sorting of names stays clear.

\paragraph*{Asynchronous CCS}

The first process calculus we consider is \emph{asynchronous CCS} \cite{1980}. In CCS, processes communicate through outputs and inputs
with or without value-passing. The variant of CCS considered here is asynchronous and does not have value passing.
Asynchrony means that the output particles do not have continuations; they can
be consumed whenever an input on the same channel name is available.

The processes of asynchronous CCS follow this syntax:
\begin{align*}
  \proc,\procB \eqdef & \outc{\hon} \sep \sproc \sep \proc | \procB \sep \new \hon \proc \sep ! \proc\\
  \sproc,\sprocB \eqdef & \nil \sep \inpc{\hon}.\proc \sep \tau. \proc\sep \sproc + \sprocB
\end{align*}

Its semantics is described by a transition relation $\trans{\act}$ where $\act$ is an action.
Instead of recursive definitions that are often used in CCS, we chose to use the replication operator $!\proc$.
This choice was made to keep proximity with the $\pi$-calculus and because we do not need the expressive
power offered by recursive definitions.
A replicated process $!\proc$ is meant to
be always available even after performing some action, i.e, if $\proc \trans{\act}\procB$ then $!\proc \trans{\act} \procB | ! \proc$.
The other transitions are standard and left to Appendix~\ref{sec:lts-accs}.

In asynchronous calculi, the choice operator can only be used for processes prefixed by an input or a $\tau$-action (or another choice, or $\nil$).
In the following we will need internal choice between processes having outputs at top level.
Internal choice $\proc \oplus\procB$ is syntactic sugar for $\tau.\proc + \tau.\procB$. This means that instead of reducing directly as $\proc + \procB \trans{\act} \procC$ if $\proc \trans{\act}\procC$ the choice will be done internally with a $\tau$ action before performing $\act$, $\proc \oplus \procB \trans{\tau} \proc \trans{\act} \procC$.

\paragraph*{Synchronous CCS with value-passing}

Another variant of CCS we consider is \emph{synchronous CCS with value-passing} \cite{1980}.
Compared to the previous variant, output particles are now allowed to have continuations and
channels can communicate natural numbers.

The processes of synchronous CCS with value-passing follow this syntax:
\begin{align*}
  \pi \eqdef & \out{\hon}{\nat} \sep \inp{\hon}{\nat} \sep \tau\\
  \proc,\procB \eqdef & \sproc \sep \proc | \procB \sep \new \hon \proc \sep ! \proc \sep \ite{\nat=\natB}{\proc}{\procB}\\
  \sproc,\sprocB \eqdef & \nil \sep \pi.\proc \sep \sproc + \sprocB 
\end{align*}

Its semantics are described by a transition relation $\trans{\act}$ where $\act$ is an action.
The actions now have the form $\outA{\hon}{\nat}{}$,$\inpA{\hon}{\nat}$.
When adding value-passing, we also add an $\ite{}{}{}$ operator to branch depending on natural numbers.
The transition relation is similar to the ones in asynchronous CCS (see Appendix~\ref{sec:lts-sccs} for the rules of the transition relation).
\paragraph*{Asynchronous $\pi$-calculus}

Another process calculus we consider is the \emph{asynchronous $\pi$-calculus} \cite{Sangiorgi-2001-book}. $\pi$-calculus is more complex than CCS in that the channels can
be used to communicate channel names and a process can generate new names throughout its execution. The variant of $\pi$-calculus we consider is
asynchronous, hence we have the same constraint as for asynchronous CCS that output particles do not have continuations.

The processes of asynchronous $\pi$-calculus follow this syntax:
\begin{align*}
  \proc,\procB \eqdef & \out{\hon}{\honB} \sep \sproc \sep \proc | \procB \sep \new \hon \proc \sep ! \proc \\
  \sproc,\sprocB \eqdef & \nil \sep \inp{\hon}{\honB}.\proc \sep \tau. \proc\sep \sproc + \sprocB \sep \match{\hov}{\hovB}\sproc
\end{align*}

Its semantics is described by a transition relation $\trans{\act}$ where $\act$ is an action.
We use an early transition semantics, meaning that when an input is performed, the name received is used to instantiate
the parameter of the input particle: $\inp{\hon}{\honC}.\proc \trans{\inpA{\hon}{\honB}} \proc\{\honB/\honC\}$.
The other rules of the transition relation are standard and left to Appendix~\ref{sec:lts-api}

The calculus considered also has the matching operator $\match{\hov}{\hovB} \proc$ that was not present in asynchronous CCS.
With this operator, the process $\proc$ can only perform actions when $\hov$ and $\hovB$ are the same channels. This means that
$\match{\hov}{\hovB}\proc\trans{\act}\procB$ is only possible when $\hov= \hovB$.
This operator is useful when combined with the choice operator as in $\procB + \match{\hov}{\hovB} \proc$ where the second branch can only
be chosen if $\hov = \hovB$.

As in asynchronous CCS, we use the internal choice $\proc \oplus \procB$ as syntactic sugar for $\tau.\proc + \tau.\procB$.

For simplicity, we assume that some names do not communicate any channels even though we use the same meta-variables as for other names,
i.e. actions on these names are $\inpc{\hon}$ and $\outc{\hon}$.
These names are the ones we use to generate barbs. We sometimes also use these names when the additional communicated channel would be irrelevant.

\paragraph*{Synchronous $\pi$-calculus}

The final calculus we consider is the \emph{synchronous $\pi$-calculus} \cite{Sangiorgi-2001-book}. As in synchronous CCS with value-passing, processes can use output as prefix and exchange natural numbers.

The processes of synchronous $\pi$-calculus with natural numbers follow this syntax:
\begin{align*}
  \pi \eqdef & \out{\hon}{\nat,\honB} \sep \inp{\hon}{\nat,\honB} \sep \tau \sep \match{\hov}{\hovB}\pi \\
  \proc,\procB \eqdef & \sproc \sep \proc | \procB \sep \new \hon \proc \sep ! \proc \sep \ite{\nat=\natB}{\proc}{\procB}\\
  \sproc,\sprocB \eqdef & \nil \sep \pi.\proc \sep \sproc + \sprocB 
\end{align*}

The actions now have the form $\outA{\hon}{\nat}{\honB}$ for bound-outputs, $\outA{\hon}{\nat,\honB}{}$ for free-outputs and $\inpA{\hon}{\nat,\honB}$
for inputs. We also have the $\ite{}{}{}$ operator to branch depending on natural numbers.
Otherwise the transition semantics is similar to the one for the asynchronous $\pi$-calculus. We refer to Appendix~\ref{sec:lts-spi} for the complete
transition relation rules.

Similarly as for asynchronous $\pi$-calculus, we assume that some names only communicate natural numbers even though we use the same meta-variables
as for other names, i.e. actions on these names are $\inpA{\hon}{\nat}$ and $\out{\hon}{\nat}{}$.
These names are the ones we use to generate barbs. We sometimes also use these names when the additional communicated channel would be irrelevant.

\paragraph*{Standard equivalences}

We define here the different equivalences for process calculi. These definitions are the same
for all the calculi we consider but are instantiated with different processes and different actions. These equivalences are weak; this
means that they abstract from internal process reductions. Weak transitions are defined as follows: we write $\Trans{}$ for the reflexive
and transitive closure of $\trans{\tau}$; and for an action $\act$ we write $\proc \Trans{\act}\procB$  if $\proc \Trans{}\trans{\act}\Trans{} \procB$.
In order to allow $\tau$ transitions to be simulated by doing nothing, we write $\Trans{\widehat{\act}}$ for $\Trans{}$ if $\act = \tau$ and $\Trans{\act}$ otherwise.

We write $\barb \proc \hon$ to indicate the possibility for $\proc$ to exhibit a barb at $\hon$, possibly after some reductions. This means that there exists $\proc'$ such that $\proc \Trans{} \proc'$ and $\proc'$ has an unguarded occurence of $\outc{\hon}$.

Structural congruence, written $\equiv$, is a syntactic congruence on processes. It states for example that the parallel composition
and the choice operator are associative and commutative.
It also states that restrictions can be commuted and moved around as long as doing so
does not create free names: $\new \hon (\proc | \procB) \equiv (\new \hon \proc) | \procB$ when $\hon \notin \fnames{\procB}$.
Processes are considered up to $\equiv$, which allows us to write $\nat$-ary parallel compositions, written $\prod_{\ind \in I} \proc_\ind$, and restriction of tuples of names, written $\new \tilde{\hon} \proc$.
The rules for structural congruence are described in Appendix~\ref{sec:str-cong}\\

In process calculi, the reference behavioural equivalence is usually barbed congruence:

\begin{df}[(weak) Barbed bisimilarity and congruence]\,
  \begin{itemize}
  \item A symmetric relation $\rel$ is a barbed bisimulation if for all processes $\proc,\procB$ such that $\proc\rel \procB$:
    \begin{itemize}
    \item If $\proc \Trans{} \proc'$ then there exists $\procB'$ such that $\procB\Trans{} \procB'$ and $\proc'\rel \procB'$
    \item For any name $\hon$, if $\barb \proc \hon$ then also $\barb \procB \hon$.
    \end{itemize}
  \item Barbed bisimilarity, written $\barbedbis$, is the largest barbed bisimulation.
  \item Two processes $\proc,\procB$ are barbed congruent, written $\proc \barbeq \procB$, if for all contexts $C$, $C[\proc] \barbedbis C[\procB]$.
  \end{itemize}
\end{df}

Another variant of barbed congruence that is sometimes considered is open barbed bisimilarity \cite{Honda-1995}: the equivalence defined as the largest barbed bisimulation that is a congruence.
When proving characterisation of open barbed bisimilarity with bisimilarity, there are no issues with image finiteness as barbed congruence is both a barbed bisimulation and a congruence.

In asynchronous calculi, the usual characterization of barbed congruence is given by asynchronous bisimilarity \cite{Sangiorgi-2001-book}:
\begin{df}[Asynchronous (weak) Bisimilarity]\,
  \begin{itemize}
  \item A symmetric relation $\rel$ is a bisimulation if for all processes $\proc,\procB$ such that $\proc \rel \procB$ 
    for any action $\act$ such that $\proc \Trans{\act} \proc'$:
    \begin{itemize}
    \item if $\act$ is an input then there exists $\procB'$ such that $\procB|\outc{\act} \Trans{} \procB'$ and $\proc'\rel \procB'$
    \item otherwise there exists $\procB'$ such that $\procB \Trans{\widehat{\act}} \procB'$ and $\proc'\rel \procB'$.
    \end{itemize}
  \item Bisimilarity, written $\bisim$, is the largest bisimulation.
  \end{itemize}
\end{df}
Where, for CCS if $\act = \inpc{\hon}$ then $\outc{\act} = \outc{\hon}$ and for $\pi$-calculus if $\act= \inpA{\hon}{\honB}$ then $\outc{\act}=\out{\hon}{\honB}$

In synchronous $\pi$-calculus, bisimilarity does not directly coincide with barbed congruence, to obtain the characterization we need
to take the closure under substitutions of bisimilarity. In fact, the equivalence that coincides with bisimilarity is barbed equivalence.
It is a well known result that the closure under substitutions of bisimilarity is the largest congruence included in bisimilarity.
When considering synchronous $\pi$-calculus, we will focus on the coincidence between bisimilarity and barbed equivalence.

\begin{df}[(weak) Bisimilarity]\,
  \begin{itemize}
  \item A symmetric relation $\rel$ is a bisimulation if for all processes $\proc,\procB$ such that $\proc \rel \procB$ 
    for any action $\act$, if $\proc \Trans{\act} \proc'$ then there exists $\procB'$ such that $\procB \Trans{\widehat{\act}} \procB'$ and $\proc'\rel \procB'$
  \item Bisimilarity, written $\bisim$, is the largest bisimulation.
  \end{itemize}
\end{df}

\begin{df}[Barbed equivalence]
  Two processes $\proc,\procB$ are barbed equivalent, written $\proc \barbequiv \procB$, if for all processes $\procC$ and tuple of names $\tilde{\hon}$, $\new \tilde{\hon} (\proc | \procC) \barbedbis \new \tilde{\hon} (\procB | \procC)$.
\end{df}

\section{Weighted Barbs}
In this section we introduce two notions of weighted barbs, one for asynchronous calculi and one for synchronous calculi.
We also show that the resulting barbed congruence coincides with the usual one and sketch a proof of characterisation of barbed congruence
as bisimilarity using weighted barbs.

We start with the definition of weighted barbs for asynchronous calculi.

\begin{df}[Weighted barbs for asynchronous calculi]
  \label{def:async-wbarb}
  We say that a process $\proc$ has weighted barb at $\hon^\nat$, written $\wbarb \proc \hon \nat$, if there exists $\procB$ such that $\proc \Trans{} \equiv \underbrace{\outc{\hon}|\dots|\outc{\hon}}_{\nat \text{ times }} | \procB$.
\end{df}

This definition does not impose that $\nat$ is unique: if $\wbarb \proc \hon \nat$ and $\natB\leq \nat$, then $\wbarb \proc \hon \natB$ also holds.
For synchronous calculi this definition would not make sense as output particles can have continuations and it becomes difficult
to observe syntactically what multiplicity to give to certain barbs. For example: Does the process $\proc = \outc{\hon}.\tau.\outc{\hon}$ have only have barb $\hon^1$ or also $\hon^2$?
Its asynchronous counterpart could be written $\outc{\hon}|\tau.\outc{\hon}$ which can reduce to $\outc{\hon}|\outc{\hon}$ and therefore has barb at $\hon^2$.
In contrast, $\proc$ needs to perform some internal reduction between the two outputs at $\hon$ and therefore one could argue that it should only
have barb at $\hon^1$.
Another issue, is that if we wanted to count for example the number of unguarded barbs, the test on barbs would discriminate $\outc{\hon}.\outc{\hon}$
and $\outc{\hon} | \outc{\hon}$ which are bisimilar. These are the kind of problems that bring into the realm of true-concurrency semantics,
where actions can occur at the same time instead of allowing the different interleavings of these actions.

To settle these issues, we require that the barb in itself provides explicitly its weight by communicating a natural number. Hence the following definition:
\begin{df}[Weighted barbs for synchronous calculi]
  \label{def:sync-wbarb}
  For $\proc$ in a synchronous calculus, $\proc$ has weighted barb at $\hon^\nat$, written $\wbarb \proc \hon \nat$, if there exists $\procB$ such that $\proc \Trans{} \procB$ and $\procB$ has an unguarded occurence of $\out{\hon}{\nat}$.
\end{df}

We can now instantiate the usual definition of barbed congruence with weighted barbs to replace barbs.

\begin{df}[Weighted barbed bisimilarity and congruence]\,
  \begin{itemize}
  \item A symmetric relation $\rel$ is a weighted barbed bisimulation if for all $\proc,\procB$ such that $\proc\rel \procB$ :
    \begin{itemize}
    \item If $\proc \Trans{} \proc'$ then there exists $\procB'$ such that $\procB\Trans{} \procB'$ and $\proc'\rel \procB'$
    \item For any name $\hon$ and natural number $\nat$, if $\wbarb \proc \hon \nat$ then also $\wbarb \procB \hon \nat$
    \end{itemize}
  \item Weighted barbed bisimilarity, written $\wbarbedbis$, is the largest weighted barbed bisimulation.
  \item Two processes $\proc,\procB$ are weighted barbed congruent, written $\proc \wbarbeq \procB$, if for all contexts $C$, $C[\proc] \wbarbedbis C[\procB]$.
  \item Two processes $\proc,\procB$ are weighted barbed equivalent, written $\proc \wbarbequiv \procB$, if for all processes $\procC$ and tuple of names $\tilde{\hon}$, $\new \tilde{\hon} (\proc | \procC) \wbarbedbis \new \tilde{\hon} (\procB | \procC)$.
  \end{itemize}
\end{df}

In order to understand how these weighted barbs can help us with proving the characterisation of barbed congruence as bisimilarity, let us take a look at
the usual method used to make this proof \cite{Sangiorgi-2001-book}. The inclusion of bisimilarity in barbed congruence usually
follows from bisimilarity being a congruence, this part of the proof is not impacted by the use of weighted barbs.
We focus on the inclusion of barbed congruence in bisimilarity :
\begin{enumerate}
\item Bisimilarity is stratified in relations $\bisim^\nat$ where bisimulation games are played up-to depth $\nat$, and the relation $\bisim^\omega$
  is defined as the intersection of all the $\bisim^\nat$.
  Thus $\proc \bisim^\omega \procB$ means that for any fixed $\nat$, $\proc$ and $\procB$ cannot be distinguished by a bisimulation game up-to depth $\nat$.
\item $\bisim^\omega$ is shown to coincide with $\bisim$ for image-finite processes.
\item For two image finite processes $\proc,\procB$ such that $\proc \nbisim \procB$, there exists $\nat$ such that $\proc {\not \mathrel{\bisim^\nat}} \procB$ and therefore there exists a bisimulation game of length at most $\nat$ that distinguishes $\proc$ and $\procB$.
\item One defines inductively a context that follows this bisimulation game and can distinguish $\proc$ and $\procB$ within barbed bisimulation. Hence $\proc \nbarbeq \procB$. In this inductive construction we need the image-finiteness hypothesis in order to have a finite number of induction hypotheses to apply and keep a finite context.
\end{enumerate}

We can see that there are two places where image-finiteness is important, in points (2) and (4), so if we do not want to require image-finiteness
we need to focus on these two points.

In point (4), one solution is to build a universal context. This means that instead of only testing the actions from
the bisimulation game, the context will be able to test all possible actions. This set of actions is finite because the number of free names in the
processes is finite. This way, we will only need one induction hypothesis for all the possibles images of the processes as their free names
are bound by the union of their previous free names and the names present in the action performed.

In point (2), this restriction to image-finite processes means that we need to consider infinite bisimulation games. This was handled by
Sangiorgi \cite{Sangiorgi-2001} using transfinite induction, however this technique required the use of choices between infinitely many processes and we
want to keep the processes finite. The solution we consider is to transform the previous induction steps when building the universal context
into recursion steps of the context. Most of the operations performed in the induction proof can be performed at the process level without too
many difficulties. However one operation that cannot be done is generating fresh names that can be used to perform barbs. This is where weighted
barbs come into play: while keeping the number of available names finite, weighted barbs give access to an infinite number of different barbs.

The weighted barbs can, for example, be used to count the depth at which the bisimulation game is simulated by the context and thus distinguish two
different iterations of the recursions within the context.

For each of the calculi considered, we show that we can build contexts that will relate weighted barbed bisimilarity with barbed bisimilarity.
\begin{lm}
  For any processes $\proc,\procB$, there exist a tuple of names $\tilde{\hon}$ and a tester process $T$ such that if
    $\new \tilde{\hon} (\proc | T) \barbedbis \new \tilde{\hon}(\procB | T)$ then $\proc \wbarbedbis \procB$.
\end{lm}

\begin{proof}
  We start with the asynchronous case.
    We show the property for processes that can only make weighted barbs on one name $\honB$, the general case can be deduced from this one through a simple induction.    
    Let $\hov,\hovB\notin \fnames{\proc,\procB}$, we introduce the following definitions
    \begin{mathpar}

      G_0 \eqdef \outc{\hof_1}\oplus \outc{\hof_2} \oplus \outc{\hof_3} \and
      G_1 \eqdef \outc{\hof_2} \oplus \outc{\hof_3} \and
      G_2 \eqdef \outc{\hof_1}\oplus \outc{\hof_3} \and
      G_3 \eqdef \outc{\hof_1}\oplus \outc{\hof_2}\\
      F\eqdef \inpc{\hof_1}.\nil | \inpc{\hof_2}.\outc{\hov} | \inpc{\hof_3}.\outc{\hovB} | !\honB.(\inpc{\hof_1}.G_1 \oplus \inpc{\hof_2}.G_2 \oplus \inpc{\hof_3}.G_3) \\
      T \eqdef \new \hof_1, \hof_2, \hof_3\, (F | G_0)
    \end{mathpar}
    We show that for any $\nat,\natB,\proc,\procB,\ind,\indB$ such that $\wbarb \proc \honB \nat, \nwbarb \proc \honB {\nat+1},\wbarb \procB \honB \natB, \nwbarb \procB \honB {\natB+1}$ if $(\nat,\ind) \neq (\natB,\indB)$ then $\new \honB (\proc | F | G_\ind) \nbarbedbis \new \honB(\procB | F | G_\indB)$. This is shown by induction on $\nat$ and $\natB$, the idea being that (considering $\natB\geq \nat$) $\new \honB(\procB | F | G_\indB)$ can reduce to some $\new \honB(\procB' | F | G_\indC)$ such that if $\natB\neq\nat$ then $\wbarb {\procB'} \honB \nat, \nwbarb {\procB'} \honB {\nat+1}$ and $\indC\neq \ind$ and if $\natB = \nat$, without loss of generality assuming $\ind \neq 0$ then $\wbarb \procB \honB {\nat-1}, \nwbarb \procB \honB {\nat}$ and $\indC= \ind$, this way for any reduction of $\new \honB (\proc | F | G_\ind)$ either the new $\nat$ will be different from $\natB-1$ or the new $\ind$ will be different from $\indC$.\\
    We conclude by showing that $\{ (\proc,\procB) | \hov,\hovB\notin \fnames{\proc,\procB}\text{ and } \fnames{\proc,\procB}= \{\honB\} \text{ and } \new \honB (\proc | T) \barbedbis \new \honB (\procB |T)\}$ is a weighted barbed bisimulation.\\

  For the synchronous case, all we need to do is to build a process that synchronizes with the output $\out{\hon}{\nat}$ and generates $\nat$ outputs on $\honB$ where $\honB$ is taken fresh and combine it with the previous context $T$. This process is the following :
  \[ !\inp{\hon}{\nat}. \ite{\nat = 0}{\nil}{(\outc{\honB} | \out{\hon}{\nat-1})} \]
\end{proof}

From this result we can deduce that for each of the calculi we consider we have that weighted barbed congruence coincides with barbed congruence
and weighted barbed equivalence coincides with barbed equivalence.
\begin{thm}[Weighted/non-weighted]\,
  \begin{itemize}
  \item $\wbarbeq = \barbeq$
  \item $\wbarbequiv = \barbequiv$
  \end{itemize}
\end{thm}

\section{Asynchronous CCS}
\label{sec:ccs}

The goal of this section is to prove that weighted barbed congruence is included in bisimilarity in asynchronous CCS using universal distinguishing contexts that simulate bisimulation games.

We chose to start with asynchronous CCS as it is the simplest of the calculi we will consider. This is mainly because a process cannot introduce new
free names; bound names can be introduced using restrictions but the actions on these names will not be observed by any bisimulation game.
Therefore, we can build universal contexts to test only a fixed, finite set of names $A$. The role of the context will be to
choose one action $\honB\in A$ and provide an action on that name for the tested process to synchronize with. However, when comparing two processes, we need to ensure that each
instance of the context chooses the same action to provide. To do so we use unique barbs for each action in order to distinguish the processes when two
different actions were chosen; for this we take a finite set of fresh names $X_A=\{\hov_{\inpc{\honB}}, \hov_{\outc{\honB}} | \honB\in A\}$ (with $2*|A| = | X_A|$). We do not need to use weighted barbs
on these names as we only have a finite number of actions.
This way we can know if both contexts chose the same action. However, this is not sufficient: 
comparing $\proc$ and $\procB$, if the context of $\proc$ chooses action $\act$ and the one of $\procB$ chooses action $\actB$, then $\procB$ could synchronize with $\actB$ and then with $\act$ in the next iteration, hence exhibiting the barbs corresponding to $\act$. This is where weighted
barbs come into play, we use them to count the number of iterations of the context that were performed, we take a fresh name $\hon$ and on the $\nat$-th iteration, the context should provide $\nat$ barbs at $\hon$. 

We build a universal context $E$ such that for any processes $\proc,\procB$ such that
$\fnames{\proc,\procB}\cap (X_A \cup \{\hon\}) = \emptyset$ and $\{ \outc{\honB},\inpc{\honB} | \honB \in \fnames{\proc,\procB}\} \subseteq A$,
we have  that if $\proc | E \wbarbedbis \procB | E$ then $\proc \bisim \procB$.\\
We define $E$ as follows :
\begin{mathpar}
  \mathtt{Main} \eqdef \prod_{\honB\in A}
  \begin{array}[h]{rl}
    &!\inpc{\hof}.(\mathtt{Test}_{\inpc{\honB}} \oplus \inpc{\honB}. (\outc{\hof} | \inpc{\hoc}.(\outc{\hon} | \outc{\hoc})))\\
    |&!\inpc{\hof}.(\mathtt{Test}_{\outc{\honB}} \oplus (\outc{\honB}| \outc{\hof} | \inpc{\hoc}.(\outc{\hon} | \outc{\hoc})))\\
  \end{array}
  \and
  \mathtt{Test}_\act \eqdef \outc{\hov_\act} \oplus \outc{\hoc}
  \and
  N_\indC \eqdef \prod_{1\leq \ind \leq \indC} \inpc{\hoc}.(\outc{\hon} | \outc{\hoc})
  \\
  E_\indC \eqdef \new \hof,\hoc (\mathtt{Main} | N_\indC | \outc{\hof})
  \and
  E \eqdef E_0
\end{mathpar}

\begin{itemize}
\item $\hof$ is used for the recursive calls of the context, in \texttt{Main}. We have two replicated inputs on $\hof$ for each name $\honB \in A$, one for the input and one for the output.
  This means that at each recursive call, one of the actions will be chosen non deterministically.
  At the beginning there is one output $\outc{\hof}$ to trigger the first iteration and at the end of each execution a
  new output $\outc{\hof}$ is provided.
\item $\hoc$ and $N_\indC$ are used to know which is the current iteration, $\outc{\hoc}|N_\indC \Trans{} \outc{\hoc} | \underbrace{\outc{\hon}|\dots | \outc{\hon}}_{\indC \text{ times }}$, the important thing is that it has barb at $\hon^\indC$ and does not have barb at $\hon^{\indC+1}$. We also have that
  $E_\indC \Trans{\act} E_{\indC+1}$ for any natural number $\indC$ and action $\act\in A$.
\end{itemize}

In order to prove the expected result we need to remark a few properties:
\begin{itemize}
\item $T_{\act,\indC} \eqdef \new \hof,\hoc (\mathtt{Main} | \mathtt{Test}_\act | N_\indC)$ is the only process such that $E_\indC \Trans{}T_{\act,\indC}$, $\barb {T_{\act,\indC}} {\hov_\act}$, $\wbarb {T_{\act,\indC}} \hon \indC$, $\nwbarb {T_{\act,\indC}} \hon {\indC+1}$ and for any action $\actB\neq \act$, $\nbarb {T_{\act,\indC}} {\hov_\actB}$.
\item We define $C_{\act,\indC} \eqdef \left\{
    \begin{array}[h]{l}
      \new \hof,\hoc ((\mathtt{Test}_\act \oplus \act. (\outc{\hof} | \inpc{\hoc}.(\outc{\hon} | \outc{\hoc}))) | N_\indC) \text{ if }\act \text{ is an input }\\
      \new \hof,\hoc ((\mathtt{Test}_\act \oplus (\act | \outc{\hof} | \inpc{\hoc}.(\outc{\hon} | \outc{\hoc}))) | N_\indC)\text{ if }\act\text{ is an output }
    \end{array}\right. $\\
  $C_{\act,\indC}$ is the only process such that $E_\indC  \Trans{} C_{\act,\indC}$, $C_{\act,\indC} \Trans{} T_{\act,\indC}$, $C_{\act,\indC} \Trans{\act} E_{\indC+1}$ and $C_{\act,\indC} \not \Trans{} T_{\actB,\indC}$ for $\actB\neq \act$.
\end{itemize}

\begin{lm}
  \label{lm:accs-bisim}
  The following relation  is a bisimulation.
  \[\rel_{A,X_A,\hon} = \{(\proc,\procB) | \exists \indC,
    \begin{array}[h]{rl}
      &\proc| E_\indC \wbarbedbis \procB | E_\indC\\
      \wedge&\fnames{\proc,\procB}\cap (X_A \cup \{\hon\}) = \emptyset \\
      \wedge&\{ \outc{\honB},\inpc{\honB} | \honB \in \fnames{\proc,\procB}\} \subseteq A
    \end{array}
    \}\]
\end{lm}
\begin{proof}
  $\wbarbedbis$ is symmetric therefore $\rel_{A,X_A,\hon}$ is symmetric.\\
  Let $(\proc,\procB)\in \rel_{A,X_A,\hon}$.\\
  If $\proc \Trans{\act} \proc'$, then $\dual{\act} \in A$, we have that $E_\indC \Trans{} C_{\dual{\act},\indC}\Trans{\dual{\act}}E_{\indC+1}$ therefore $\proc | E_\indC \Trans{} \proc | C_{\dual{\act},\indC}\Trans{} \proc'| E_{\indC+1}$. We have that $\proc| E_\indC \wbarbedbis \procB | E_\indC$ therefore there exists $\procB',E'$ such that $\procB | E_{\indC} \Trans{} \procB' | E'$, $\proc | C_{\dual{\act},\indC} \wbarbedbis \procB'|E'$ and there exists a trace $\tr$ such that $\procB \Trans{\tr} \procB'$ and $E_{\indC}\Trans{\dual{\tr}} E'$.\\
  $\proc | C_{\dual{\act},\indC} \Trans{} \proc | T_{\dual{\act},\indC}$ therefore there exists $\procB'',E''$ such that $\procB'|E'\Trans{} \procB''|E''$ and
  $\barb {\procB''|E''} {\hov_{\dual{\act}}}$, $\wbarb {\procB''|E''} \hon \indC$, $\nwbarb {\procB''|E''} \hon {\indC+1}$ and for any action $\actB\neq \dual{\act}$, $\nbarb {\procB''|E''} {\hov_\actB}$, which is only possible if $E''= T_{\dual{\act},\indC}$.\\
  Similarly we obtain that $E' \not \Trans{} T_{\actB,\indC}$ for some $\actB\neq \dual{\act}$, hence $E'= C_{\dual{\act},\indC}$\\
  $\proc| C_{\dual{\act},\indC} \Trans{} \proc'| E_{\indC+1}$ therefore there exists $\procB''$ and $E''$ such that $\procB'|C_{\dual{\act},\indC} \Trans{} \procB''| E''$ and  $\proc'| E_{\indC+1} \wbarbedbis \procB''| E''$.
  We have that for all $\actB\in A$, $\proc'| E_{\indC+1} \Trans{} \proc'| T_{\actB,\indC+1}$.\\
  If $\act$ is an output, with a similar reasoning as earlier we obtain that $E''= E_{\indC+1}$, hence $(\proc',\procB'') \in \rel_{A,X_A,\hon}$.\\
  Otherwise either $E''= E_{\indC+1}$ in which case we conclude in the same way, or $E''= \outc{\act} | E_{\indC+1}$, hence $\procB|\outc{\act} \Trans{} \procB''| \outc{\act}$ and $(\proc', \procB''|\outc{\act}) \in \rel_{A,X_A,\hon}$.
\end{proof}

It is now easy to show that $\wbarbeq \subseteq \bigcup_{A,X_A,\hon} \rel_{A,X_A,\hon} \subseteq \bisim$, hence the following theorem :
\begin{thm}
  $\wbarbeq \subseteq \bisim$.
\end{thm}

\section{Synchronous CCS}
\label{sec:sccs}

In synchronous calculi, the definition of weighted barbs changes; rather than counting the multiplicity of the barbs, as in Definition~\ref{def:async-wbarb}, we observe directly a natural number provided by the barb, as in Definition~\ref{def:sync-wbarb}.
Therefore the calculus considered needs to be able to exchange natural numbers. Hence, the synchronous variant of CCS we consider
is \emph{Synchronous CCS with value-passing}.

Compared to \emph{asynchronous CCS} there are two main differences that
we need to take into account in the proof showing inclusion of weighted barbed congruence in bisimilarity:
\begin{itemize}
\item We need to use the synchronous version of weighted barbs, therefore the context can directly use natural numbers
  in the barbs. This simplifies the context as we do not need to simulate a counter that we increment at each
  iteration, we simply increment a natural number.
\item The calculus uses value-passing, meaning that actions are of the form $\outA{\hon}{\nat}{},\inpA{\hon}{\nat}{}$.
  The number of possible actions is no longer finite. We need to add a way to generate natural numbers.
\end{itemize}

\subsection{Number generator}

In order to generate any natural number at will, we use a replicated process that will enumerate natural numbers and can stop at any time to
return the current natural number:
\[  \mathtt{Gen} \eqdef !\inp{\mathtt{gen}}{\nat}. \new \hofB \left(
  \begin{array}[h]{rl}
    &!\inp{\hofB}{\ind}.(\out{\hofB}{\ind+1} \oplus (\out{\hoc}{\ind} \oplus (\out{\hon}{\nat} + \out{\honC}{\ind})))\\
    |& \out{\hofB}{0}
  \end{array}\right)\]
We also need to check that both instances of the context chose the same natural number in
the bisimulation game, to do so we use two fresh names $\hon$ and $\honC$. As in asynchronous CCS, $\hon$ is used to make a
barb with the index of the current iteration as weight. The name $\honC$ is used to make a barb with the selected natural number as
weight. We use a return channel $\hoc$ to return the selected natural number.

After\0 an\0 execution\0 of\0 $\inp{\mathtt{gen}}{\nat}\0$ there\0 is\0 a\0 residual\0 $\nu\0 \hofB\0 (!\inp{\hofB\0}{\ind\0}\dots\0)$.
This\0 is\0 not\0 an\0 issue\0 because\\ $\nu \hofB (!\inp{\hofB}{\ind}\dots)\bisim \nil$; and we can workup-to bisimilarity.

Remark that even though we are in a synchronous setting where the choice operator can be used with output prefixed processes, we still use
the internal choice operator $\oplus$, this is to allow reductions that will discard some choices without committing to only one choice:
with $\out{\hoc}{\ind} + (\out{\hon}{\nat} + \out{\honC}{\ind})$ we cannot reduce to $\out{\hon}{\nat} + \out{\honC}{\ind}$
which will be necessary in the proofs as it excludes all the barbs allowed by further reductions.
Hence $\out{\hoc}{\ind}$ is used in an internal choice.

\subsection{Universal context}

Another consequence of value-passing is that we must treat the cases of input and output differently.
For outputs, we can directly send the natural number obtained by the number generator. However, for inputs
we must first provide an input that receives any natural number, and then we compare it with the
natural number obtained by the number generator.

In order to distinguish the different actions we use two fresh names $\honB,\honD$. Name $\honB$ is used
to make a barb weighted with an index corresponding to the name on which the action is performed. Name $\honD$
is used to distinguish between inputs and outputs; it will have weight $0$ for inputs and $1$ for outputs.

We can now construct the universal context for a set of names $A$ and fresh names $\hon,\honB,\honC,\honD$:

\begin{mathpar}
  \mathtt{Main} \eqdef \mathtt{Inp} | \mathtt{Out}
  \and
  \mathtt{Inp} \eqdef \prod_{\hov\in A} !\inp{\hof}{\nat}.\out{\mathtt{gen}}{\nat}.\inp{\hoc}{\ind}.
  \inp{\hov}{\indB}.\ite{\ind = \indB}{(\mathtt{Test\_inp}_\hov \oplus (\out{\hof}{\nat+1}))}{\nil}
  \and
  \mathtt{Out} \eqdef \prod_{\hov\in A} !\inp{\hof}{\nat}.\out{\mathtt{gen}}{\nat}.\inp{\hoc}{\ind}.
  \out{\hov}{\ind}.(\mathtt{Test\_out}_\hov \oplus (\out{\hof}{\nat+1}))
  \and
  \mathtt{Test\_inp}_\hov \eqdef \out{\honB}{\ind_\hov} + \out{\hon}{\nat} + \out{\honD}{0}
  \and
  \mathtt{Test\_out}_\hov \eqdef \out{\honB}{\ind_\hov} + \out{\hon}{\nat} + \out{\honD}{1}
  \\
  E_\indC \eqdef \new \hof,\hoc (\mathtt{Main} | \out{\hof}{\indC})
  \and
  E \eqdef E_0
\end{mathpar}

The crucial lemma is then:
\begin{lm}
  The following relation is a bisimulation up-to bisimilarity.
  \[\rel_{A} = \left\{(\proc,\procB) | \exists \indC,
    \begin{array}[h]{rl}
      &\proc| E_\indC \wbarbedbis \procB | E_\indC\\
      \wedge&\hon,\honB,\honC,\honD \notin \fnames{\proc,\procB}\\
      \wedge&\fnames{\proc,\procB} \subseteq A
    \end{array}
    \right\}\]
\end{lm}

Thus we deduce that weighted barbed congruence is included in bisimilarity:

\begin{thm}
  $\wbarbeq \subseteq \bisim$
\end{thm}

The only synchronous calculi we consider, in this section and in Section~\ref{sec:spi}, use value passing. However, similar ideas can be used to obtain the same results in synchronous calculi without value passing, this is discussed in the following remark.

\begin{rem}[Synchronous calculi without value-passing]\. \\
  \0The\0 definition\0 we\0 use\0 for\0 synchronous\0 weighted\0 barbs\0 requires\0 that\0 the\0 calculus\0 allows\0 value\-passing\0 of\0 natural\0 numbers,\0 which\0 is\0 not\0 always\0 desirable.\0 With\0 synchronous\0 calculi\0 without\0 value-passing,\0 we\0 can\0 still\0 use\0 the\0 idea\0 of\0 weighted\0 barbs\0 by\0 considering\0 the\0 asynchronous\0 definition\0 of\0 weighted\0 barbs.\0
  One\0 tricky\0 part\0 when\0 doing\0 this\0 is\0 that,\0 in\0 a\0 synchronous\0 calculus,\0 bisimilarity\0 is\0 not\0 a\0 (asynchronous)\0 weighted\0 barbed\0 bisimulation:\0 the\0 processes\0 $\outc{a}| \outc{a}$\0 and\0 $\outc{a}.\outc{a}$\0 are\0 equated\0 by\0 bisimilarity\0 and\0 distinguished\0 by\0 weighted\0 barbed\0 bisimilarity.\0

  This means that we can only use the usual barbed bisimilarity in order to prove the inclusion of bisimilarity in barbed congruence.
  In particular, the proof of coincidence between (asynchronous) weighted barbed congruence and barbed congruence relies on the following property of asynchronous calculi:
  the weight of the barbs coincide with the amount of consecutive (usual) barbs that can be performed, this means that $\wbarb \proc \honB \nat, \nwbarb \proc \honB {\nat+1}$ if and only if there exists $\proc'$ such that $\proc \trans{\outc{\honB}} \proc'$ and $\wbarb \proc \honB {\nat-1}, \nwbarb \proc \honB \nat$.\\
  This property does not hold in synchronous calculi, but it can be recovered by requiring that names used to perform weighted barbs are used in an asynchronous way.
  This way, we can use (asynchronous) weighted barbed congruence to obtain a characterisation of barbed congruence with bisimilarity in a synchronous calculus.

\end{rem}

\section{Asynchronous $\pi$-calculus}

In $\pi$-calculus, names can be communicated and therefore new free names can appear along the execution of a process.
As a consequence, the set of possible actions a process can perform is not fixed but can evolve after some actions.
To take this into account, we define name providers: a structure of pool of names that a process can interrogate to obtain
any name of the pool. Name providers can also be updated to add new names to the pool of names.
However, at each step, the number of possible actions stays finite; let us consider a process $\proc$, the potential actions of $\proc$ are of the form $\outA{\hon}{\honB}{},\inpA{\hon}{\honB}$
with $\hon,\honB \in \fnames{\proc}$ or also $\outA{\hon}{}{\honC}$ and $\inpA{\hon}{\honC}$ with $\hon\in \fnames{\proc},\honC\notin \fnames{\proc}$.
In the first two cases, providing the action is similar to the case of asynchronous CCS as the number of possible actions is bound by the free names of the process, these actions do not introduce new free names. In the last two cases, reasoning up to $\alpha$-conversion, it suffices to consider one instance of such $\honC$.

Still, these new names introduced have to be considered for future actions, for example if $\proc \trans{\outA{\hon}{}{\honC}} \proc'$
we have $\fnames{\proc'} \subseteq \fnames{\proc}\cup \{\honC\}$.

\subsection{Name providers}

A name provider for a set of names $A$ is a process $\mathtt{Prov}_A^\hof$ that can be interrogated at $\hof$ and will non-deterministically return
any name of $A$. This means that for any name $\hon\in A$,
$\mathtt{Prov}^\hof_A \trans{\inpA{\hof}{\hoc}}\trans{\outA{\hoc}{\hon}{}} \mathtt{Prov}^\hof_A$.
We should also be able to update a name provider to add some name $\hon\notin A$, from $\mathtt{Prov}^\hof_A$ to $\mathtt{Prov}^\hof_{A\cup \{\hon\}}$.

The name provider will have the form :
\[ \mathtt{Prov}^\hof_A \eqdef \prod_{\hon\in A} !\inp{\hof}{\hoc}. (\out{\hoc}{\hon} \oplus \mathtt{Test}_{\hon})\]

Where $\mathtt{Test}_{\hon}$ is used to distinguish which branch was selected. In order to extend the name provider with a name $\honB$, we just have
to add $!\inp{\hof}{\hoc}. (\out{\hoc}{\honB} \oplus \mathtt{Test}_{\honB})$ in parallel.

In the process $\mathtt{Test}_{\hon}$ we want to be able to test:
\begin{enumerate}
\item that the selected branch is indeed the one corresponding to $\hon$;
\item in which iteration of the whole context was this branch selected. This is to remove the cases where the context makes one more iteration to
  retrieve the barbs of the other tests;
\item a barb on an additional channel that will be used to distinguish multiple calls to the name provider within the same iteration of the context.
\end{enumerate}

For point (1), we associate to each name $\hon\in A$ a specific natural number $\ind_\hon$ in $1,\dots,|A|$ ($\ind_\hon \neq \ind_\honB$ if $\hon\neq \honB$) and take $|A|+1$ distinct names which we write $\underline{0},\underline{1},\dots,\underline{|A|}$. The idea is that an input $\inp{\underline{\ind_\hon}}{\hofB}$ generates $\ind_\hon$ barbs on $\hofB$.
The definitions have the form $!\inp{\underline{\ind_\hon}}{\hofB}.(\outc{\hofB} | \out{\underline{\ind_\hon-1}}{\hofB})$ .
And in order to build a new $\underline{\ind_\hon}$, we provide a channel $\mathtt{max}$ that provides $\underline{\ind_\honB}$ such that $\ind_{\honB}$ is maximal
among the current names provided. Last, to use this construction we take a fresh name $w_1$ on which weighted barbs are made.

For point (2), the idea will be the same as for asynchronous CCS; the name we will use to trigger the barbs depending on the iterations is $\hocC$.

For point (3), we simply add an output on a channel name $\hocB$ that the other parts of the context can use to trigger other barbs.

We then have $\mathtt{Test}_{\hon}= \out{\underline{\ind_\hon}}{w_1} \oplus \outc{\hocC} \oplus \outc{\hocB}$.

Hence the complete name provider is :
\[
  \mathtt{Prov}^\hof_A \eqdef \new \tilde{\underline{\indC}} \left(
    \begin{array}[h]{rl}
      &\prod_{\hon\in A} !\inp{\hof}{\hoc}. (\out{\hoc}{\hon} \oplus \mathtt{Test}_{\hon})\\[.1cm]
      |& \,\out{\mathtt{max}}{\underline{\indC}}\\[.1cm]
      |& \,\prod_{\ind\leq \indC} !\inp{\underline{\ind}}{\hon}.(\outc{\hon} | \out{\underline{\ind-1}}{\hon})
    \end{array}\right)
\]
where $\indC = |A|$ and $\tilde{\underline{\indC}} = \{\underline{\ind} | \ind\leq \indC\}$.

And, in order to add a name to a provider we use the following process :
\[ \mathtt{Add\_Prov}_\hon \eqdef \inp{\mathtt{max}}{\underline{\indC}}. \new \underline{\ind_\hon} \left(
    \begin{array}[h]{rl}
      &!\inp{\hof}{\hoc}.(\out{\hoc}{\hon} \oplus \mathtt{Test}_{\hon})\\[.1cm]
      | &!\inp{\underline{\ind_\hon}}{\honB}.(\outc{\honB} | \out{\underline{\indC}}{\honB})\\[.1cm]
      | &\out{\mathtt{max}}{\underline{\ind_\hon}}
    \end{array}
  \right)
\]

This way we have $\mathtt{Prov}^\hof_A | \mathtt{Add\_Prov}_\hon \Trans{} \mathtt{Prov}^\hof_{A\cup \{\hon\}}$.

In order to choose which action will be performed, we need to choose two names, one for the channel used to communicate and one
that will be communicated. To do so, we perform two requests to $\mathtt{Prov}^\hof_A$. We need to distinguish the
two choices. This will be done using a fresh name $w_3$ and the name $\hocB$; on the first request, an output on $\hocB$ will not
generate any barb at $w_3$ and on the second request it will generate one barb at $w_3$, after the request we clean up the
temporary inputs at $\hocB$ we added to perform these barbs:

 \[\mathtt{Requ}(\hov,\hovB) \eqdef
   \begin{array}[h]{rl}
     &\out{\hof}{\hoc}\\
     | &\inp{\hoc}{\hov}. \left(
         \begin{array}[h]{rl}
           &\out{\hof}{\hoc}\\
           |& \inpc{\hocB}.\outc{w_3} \\
           |& \inp{\hoc}{\hovB}. (\outc{\hocB} | \inpc{w_3}.\hole)
         \end{array}
         \right)
   \end{array}
 \]

 $\mathtt{Requ}(\hov,\hovB)$ is a context where $\hole$ is a hole. Names $\hov,\hovB$ are bound in the hole (inserting a process will capture $\hov$ and $\hovB$.

\subsection{Main body}

In the main body of the universal context, we will have a channel $\hofB$ to trigger an iteration. It will start by requesting two names $\hov,\hovB$ and perform
one of these four actions : $\outA{\hov}{\hovB}{},\inpA{\hov}{\hovB},\outA{\hov}{}{\hovC},\inpA{\hov}{\hovC}$ where $\hovC$ is a new name.
We add a fresh name $w_4$ that will be used to distinguish among the four kinds of actions.
When a new name is introduced, it is added to the pool of names in the name provider.

In the case of an input we cannot control which name will be used in the synchronization, therefore when receiving a name that was already free we use the match operator
to create a deadlock when the received name does not match the name we expected to receive.

We also need to know how many iterations have already been performed (to distinguish two different iterations). To do so we use the name $\hocC$ and
a fresh name $w_2$ for which $\nat$ barbs will be available at iteration $\nat$. Similarly to what is done in asynchronous CCS, when starting
a new iteration we provide a new instance of $\inpc{\hocC}.(\outc{w_2} | \outc{\hocC})$.

\begin{mathpar}
  \mathtt{Main}_\nat \eqdef !\inpc{\hofB}.\mathtt{Requ}(\hov,\hovB)[(\mathtt{Inp_1} \oplus \mathtt{Inp_2} \oplus \mathtt{Out_1} \oplus \mathtt{Out_2})] | N_\nat
  \and
  N_\nat \eqdef \prod_{1\leq \ind \leq \nat} \inpc{\hocC}.(\outc{w_2} | \outc{\hocC})\\
  \mathtt{Inp_1} \eqdef \inp{\hov}{\hovC}.\match{\hovC}{\hovB} ((\outc{\hofB} | \inpc{\hocC}.(\outc{w_2} | \outc{\hocC})) \oplus \outc{\hocC})\\
  \mathtt{Inp_2} \eqdef \inp{\hov}{\hovC}. ((\outc{\hofB} | \inpc{\hocC}.(\outc{w_2} | \outc{\hocC}) | \mathtt{Add\_Prov}_\hovC) \oplus (\outc{w_4} \oplus \outc{\hocC}))\\
  \mathtt{Out_1} \eqdef \out{\hov}{\hovB} | ((\outc{\hofB} | \inpc{\hocC}.(\outc{w_2} | \outc{\hocC})) \oplus ((\outc{w_4}| \outc{w_4})\oplus \outc{\hocC}))\\
  \mathtt{Out_2} \eqdef \new \hovC\, \out{\hov}{\hovC} | ((\outc{\hofB} | \inpc{\hocC}.(\outc{w_2} | \outc{\hocC})| \mathtt{Add\_Prov}_\hovC) \oplus ((\outc{w_4}| \outc{w_4} | \outc{w_4})\oplus \outc{\hocC}))\\
\end{mathpar}

\subsection{Universal context}
We now have all the pieces to build the universal contexts that simulate bisimulation games.
Let $A$ be a set of names, names $w_1,w_2,w_3,w_4\notin A$ and a natural number $\indC\in \Nat$. We define the process.

\[ E(\indC,A,w_1,w_2,w_3,w_4) \eqdef \new \hofB,\hof,\mathtt{max},\hoc,\hocB,\hocC \left( \mathtt{Main}_\indC | \mathtt{Prov}^\hof_A | \outc{\hofB}\right) \]

The idea to prove that bisimilarity contains barbed congruence is similar to the proofs in CCS :
\begin{lm}
  \label{lm:api-bisim}
  The following relation is a bisimulation.
  \[\rel_{A,w_1,w_2,w_3,w_4} \eqdef \left\{(\proc,\procB) | \exists \indC,
    \begin{array}[h]{rl}
      &\proc | E(\indC,A,w_1,w_2,w_3,w_4) \wbarbeq \procB | E(\indC,A,w_1,w_2,w_3,w_4)\\
      \wedge& \fnames{\proc,\procB}\subseteq A \\
      \wedge& w_1,w_2,w_3,w_4\notin \fnames{\proc,\procB}
    \end{array}
    \right\}\]

\end{lm}

And we conclude that 
\begin{thm}
  $\wbarbeq \subseteq \bisim$
\end{thm}

\section{Synchronous $\pi$-calculus}
\label{sec:spi}

In this section, we show how both adaptations, to synchronous calculi and to communication of names, can be combined.
In synchronous $\pi$-calculus, the equivalence that coincides with bisimilarity is not barbed congruence but barbed equivalence,
therefore, instead of considering the former as in the previous sections, we consider the latter.
Most of the construction ideas can be extrapolated from the previous sections.

In this construction, some communications do not need to transmit both a natural number and a channel: when they are
irrelevant we use the placeholder $"\_"$.

\paragraph*{Number generator}

The number generator can be directly translated from synchronous CCS with value-passing to synchronous $\pi$-calculus.
We just perform some renaming, $w_5$ is the fresh name used to make a barb the selected natural number as weight and $w_2$
is the fresh name used to check the depth of the bisimulation game.

\[ \mathtt{Gen} \eqdef !\inp{\mathtt{gen}}{\nat,\hoc} \new \hofC \left(
    \begin{array}[h]{rl}
      &\out{\hofC}{0,\hoc}\\
      |& ! \inp{\hofC}{\ind,\hoc}.\left( \out{\hofC}{\ind+1,\hoc} \oplus (\out{\hoc}{\ind,\_} \oplus (\out{w_5}{\ind} + \out{w_2}{\nat})) \right)
    \end{array}
  \right)\]

\paragraph*{Name providers}

Name providers can be simplified as we do not need to keep a server for each name that provides the right number of barbs;
 the correct weighted barb is generated directly in the test component.
Moreover, the barb used to distinguish multiple calls to the name provider is also directly in the test, in order to do
this we need to ask the caller to provide a number proper to the call with $\inp{\hoc}{\indB}$.

\begin{mathpar}
  \mathtt{Prov}^\hof_A \eqdef 
  \begin{array}[t]{rl}
    &\prod_{\hon\in A} !\inp{\hof}{\nat,\hoc}. \inp{\hoc}{\indB,\_}.(\out{\hoc}{\_,\hon} \oplus (\out{w_1}{\ind_\hon} + \out{w_2}{\nat} + \out{w_3}{\indB}))\\
    |& \,\out{\mathtt{max}}{\indC}
  \end{array}
  \and
   \mathtt{Add\_Prov}_\hon \eqdef \inp{\mathtt{max}}{\indC}. 
    \begin{array}[t]{rl}
      &!\inp{\hof}{\nat,\hoc}.\inp{\hoc}{\indB,\_}.(\out{\hoc}{\_,\hon} \oplus (\out{w_1}{\indC+1} + \out{w_2}{\nat} + \out{w_3}{\indB}))\\
      | &\out{\mathtt{max}}{\indC+1}
    \end{array}
\end{mathpar}

\paragraph*{Requests}

In order to request the different variables used in the action to perform, we add the call to the number generator and adapt
to the changes made in the name provider.
For simplicity, we also use output prefix processes to do all the calls in a sequence, this wasn't allowed in asynchronous calculi.
This request context binds the names $\hov,\hovB$ and the natural number $\ind$

\[\mathtt{Requ}(\hov,\hovB,\ind) \eqdef
     \out{\hof}{\hoc}.\out{\hoc}{0,\_}.\inp{\hoc}{\_,\hov}.
           \out{\hof}{\hoc}.\out{\hoc}{1,\_}.\inp{\hoc}{\_,\hovB}.\out{\mathtt{gen}}{\nat,\hoc}.\inp{\hoc}{\ind,\_}.\hole
 \]

\paragraph*{Main body}

In the main body, there are two main differences with respect to asynchronous $\pi$-calculus:
\begin{itemize}
\item the number of the iteration is received as a parameter, thus the main body is the same for any iteration,
\item the actions performed need to either check that the received natural number corresponds to the generated one in the case of inputs,
  or send the generated natural number in the case of outputs.
\end{itemize}

\begin{mathpar}
  \mathtt{Main} \eqdef !\inp{\hofB}{\nat}.\mathtt{Requ}(\hov,\hovB,\ind)[(\mathtt{Inp_1} \oplus \mathtt{Inp_2} \oplus \mathtt{Out_1} \oplus \mathtt{Out_2})]
\\
  \mathtt{Inp_1} \eqdef \inp{\hov}{\indB,\hovC}.\match{\hovC}{\hovB} \ite{\ind=\indB}{(\out{\hofB}{\nat+1} \oplus (\out{w_2}{\nat} + \out{w_4}{0})}{\nil}\\
  \mathtt{Inp_2} \eqdef \inp{\hov}{\indB,\hovC}. \ite{\ind=\indB}{(\out{\hofB}{\nat+1} | \mathtt{Add\_Prov}_\hovC) \oplus (\out{w_2}{\nat} + \out{w_4}{1})}{\nil}\\
  \mathtt{Out_1} \eqdef \out{\hov}{\ind,\hovB}. (\out{\hofB}{\nat+1} \oplus (\out{w_2}{\nat} + \out{w_4}{2}))\\
  \mathtt{Out_2} \eqdef \new \hovC\, \out{\hov}{\ind,\hovC}.((\out{\hofB}{\nat+1}| \mathtt{Add\_Prov}_\hovC) \oplus (\out{w_2}{\nat} + \out{w_4}{3})\\
\end{mathpar}

\paragraph*{Universal context}

We now have all the pieces to construct the universal context that simulates bisimulation games.
Let $A$ a set of names, names $w_1,w_2,w_3,w_4,w_5\notin A$ and a natural number $\indC\in \Nat$. We define the process.
\[ E(\indC,A,w_1,w_2,w_3,w_4,w_5) \eqdef \new \hofB,\hof,\mathtt{max},\mathtt{gen},\hoc \left( \mathtt{Main} | \mathtt{Prov}^\hof_A | \mathtt{Gen} | \out{\hofB}{\indC}\right) \]

The idea to prove that bisimilarity contains barbed congruence is similar to the previous proofs :
\begin{lm}
  The following relation is a bisimulation up-to bisimilarity
  \[\rel_{A,w_1,w_2,w_3,w_4,w_5} \eqdef \left\{(\proc,\procB) \left|
    \begin{array}[h]{rl}
       \exists \indC,&\proc | E(\indC,A,w_1,w_2,w_3,w_4,w_5) \wbarbeq \procB | E(\indC,A,w_1,w_2,w_3,w_4,w_5)\\
      \wedge& \fnames{\proc,\procB}\subseteq A\\
      \wedge& w_1,w_2,w_3,w_4,w_5\notin \fnames{\proc,\procB}
    \end{array}
  \right.
    \right\}\] .
\end{lm}

And we conclude that 
\begin{thm}
  $\wbarbequiv \subseteq \bisim$
\end{thm}

\section{Summary of the constructions}

The different constructions above include some design choices that are not always relevant.
In this section, we summarize informally the important ideas of the constructions so that one can replicate more
easily these constructions for different process calculi.

\paragraph*{Testing}

An important idea of distinguishing contexts (not specific to our method) is to use barbs in order
to track how the context behaves, i.e., which steps were performed and which choices were made.
In our constructions, we have a test immediately after each choice; this test consists
of a unique combination of barbs :
\begin{itemize}
\item Each outcome of the choice should have a different barb: if the choice is between $\nat$ actions, then choosing action $\ind$ could
  trigger a barb at $\hon^\ind$ (for some name $\hon$),
\item If the same choice can occur multiple times, then they should trigger different barbs each time: for example,
  each choice can trigger a barb weighted by the number of previous iterations of the context combined
  with a barb weighted by the number of previous occurrences of this choice in the current iteration.
\end{itemize}

In asynchronous calculi, in order to track the number of previous iterations of the context, one can encode a counter that
will be incremented at each iteration and such that when called it triggers a weighted barb whose multiplicity matches the number of previous iterations.
This counter does not need to be replicated as it will only be used once; and we
do not need it to come from a complete encoding of the natural numbers and of operations on natural numbers.

\paragraph*{Number generators}

In process-calculi with value-passing, for example for natural numbers when considering synchronous calculi, one usually needs
to provide an infinite amount of different actions. In this case and when it is possible for the processes
to iterate over these values, the idea is to have a process that iterates over values and returns one at random.
Then, when choosing the action to consider, one can request a value to that process and use it in the action.
In our constructions, this process is a \emph{number generator}.

\paragraph*{Name providers}

In process-calculi that can exchange names, one needs a process to which names can be requested at will.
In our constructions, this process is a \emph{name provider}. It is a structure of pool of names
such that at each request it returns a name from the pool at random.
When names can be created dynamically, one needs to be able to update name providers by adding a name to the
pool.

\section{Conclusion}

\0We\0 presented\0 notions\0 of\0 \emph{weighted\0 barbs\0} and\0 the\0 behavioural\0 equivalence\0 \emph{weighted\0 barbed\0 congruence\0} for\0 both\0
asynchronous\0 and\0 synchronous\0 calculi.\0
Weighted\0 barbs\0 allow\0 more\0 distinguishing\0 power\0 compared\0 to\0 regular\0 barbs\0 and\0 therefore\0
weighted\0 barbed\0 bisimilarity\0 is\0 strictly\0 stronger\0 thany barbed\0 bisimilarity.\0
However,\0 we\0 show\0 that\0 this\0 distinction\0 does\0 not\0 lift\0 to\0 the\0 contextual\0 equivalences,\0 and\0 weighted\0 barbed\0 congruence\0
coincides\0 with\0 barbed\0 congruence\0 in\0 the\0 calculi\0 we\0 considered.\0

We\0 used\0 these\0 notions\0 to\0 showcase\0 a\0 method\0 to\0 construct\0 universal\0 contexts\0 that\0 are\0 able\0 to\0
simulate\0 bisimulation\0 games\0 and\0 allow\0 for\0 proofs\0 that\0 weighted\0 barbed\0 congruence\0
is\0 included\0 in\0 bisimilarity\0 without\0 needing\0 either\0 contexts\0 of\0 infinite\0 size\0 or\0
restriction\0 to\0 image-finite\0 processes.\0 This\0 method\0 is\0 general\0 enough\0 to\0 cover\0
\emph{asynchronous}\0 and\0 \emph{synchronous}\0 calculi,\0 as\0 well\0 as\0 variants\0 of\0 \emph{CCS}\0 and\0 variants\0 of\0 the\0 \emph{$\pi$-calculus}.\0

\bibliographystyle{eptcs}
\bibliography{main}

\begin{thebibliography}{1}
\providecommand{\bibitemdeclare}[2]{}
\providecommand{\surnamestart}{}
\providecommand{\surnameend}{}
\providecommand{\urlprefix}{Available at }
\providecommand{\url}[1]{\texttt{#1}}
\providecommand{\href}[2]{\texttt{#2}}
\providecommand{\urlalt}[2]{\href{#1}{#2}}
\providecommand{\doi}[1]{doi:\urlalt{https://doi.org/#1}{#1}}
\providecommand{\eprint}[1]{arXiv:\urlalt{https://arxiv.org/abs/#1}{#1}}
\providecommand{\bibinfo}[2]{#2}

\bibitemdeclare{article}{Deng-2007}
\bibitem{Deng-2007}
\bibinfo{author}{Yuxin \surnamestart Deng\surnameend} \&
  \bibinfo{author}{Wenjie \surnamestart Du\surnameend} (\bibinfo{year}{2007}):
  \emph{\bibinfo{title}{Probabilistic Barbed Congruence}}.
\newblock {\slshape \bibinfo{journal}{Electronic Notes in Theoretical Computer
  Science}} \bibinfo{volume}{190}(\bibinfo{number}{3}), p.
  \bibinfo{pages}{185–203}, \doi{10.1016/j.entcs.2007.07.011}.

\bibitemdeclare{article}{Fournet-2005}
\bibitem{Fournet-2005}
\bibinfo{author}{Cédric \surnamestart Fournet\surnameend} \&
  \bibinfo{author}{Georges \surnamestart Gonthier\surnameend}
  (\bibinfo{year}{2005}): \emph{\bibinfo{title}{A hierarchy of equivalences for
  asynchronous calculi}}.
\newblock {\slshape \bibinfo{journal}{The Journal of Logic and Algebraic
  Programming}} \bibinfo{volume}{63}(\bibinfo{number}{1}), p.
  \bibinfo{pages}{131–173}, \doi{10.1016/j.jlap.2004.01.006}.

\bibitemdeclare{article}{Honda-1995}
\bibitem{Honda-1995}
\bibinfo{author}{Kohei \surnamestart Honda\surnameend} \&
  \bibinfo{author}{Nobuko \surnamestart Yoshida\surnameend}
  (\bibinfo{year}{1995}): \emph{\bibinfo{title}{On reduction-based process
  semantics}}.
\newblock {\slshape \bibinfo{journal}{Theoretical Computer Science}}
  \bibinfo{volume}{151}(\bibinfo{number}{2}), p. \bibinfo{pages}{437–486},
  \doi{10.1016/0304-3975(95)00074-7}.

\bibitemdeclare{book}{1980}
\bibitem{1980}
\bibinfo{author}{Robin \surnamestart Milner\surnameend} (\bibinfo{year}{1980}):
  \emph{\bibinfo{title}{A Calculus of Communicating Systems}}.
\newblock \bibinfo{publisher}{Springer Berlin Heidelberg},
  \doi{10.1007/3-540-10235-3}.

\bibitemdeclare{book}{DBLP:books/daglib/0067019}
\bibitem{DBLP:books/daglib/0067019}
\bibinfo{author}{Robin \surnamestart Milner\surnameend} (\bibinfo{year}{1989}):
  \emph{\bibinfo{title}{Communication and concurrency}}.
\newblock \bibinfo{series}{{PHI} Series in computer science},
  \bibinfo{publisher}{Prentice Hall}.

\bibitemdeclare{inbook}{Milner-1992}
\bibitem{Milner-1992}
\bibinfo{author}{Robin \surnamestart Milner\surnameend} \&
  \bibinfo{author}{Davide \surnamestart Sangiorgi\surnameend}
  (\bibinfo{year}{1992}): \emph{\bibinfo{title}{Barbed bisimulation}}, p.
  \bibinfo{pages}{685–695}.
\newblock \bibinfo{publisher}{Springer Berlin Heidelberg},
  \doi{10.1007/3-540-55719-9_114}.

\bibitemdeclare{inbook}{Sangiorgi-2001}
\bibitem{Sangiorgi-2001}
\bibinfo{author}{Davide \surnamestart Sangiorgi\surnameend} \&
  \bibinfo{author}{David \surnamestart Walker\surnameend}
  (\bibinfo{year}{2001}): \emph{\bibinfo{title}{On Barbed Equivalences in
  $\pi$-Calculus}}, p. \bibinfo{pages}{292–304}.
\newblock \bibinfo{publisher}{Springer Berlin Heidelberg},
  \doi{10.1007/3-540-44685-0_20}.

\bibitemdeclare{book}{Sangiorgi-2001-book}
\bibitem{Sangiorgi-2001-book}
\bibinfo{author}{Davide \surnamestart Sangiorgi\surnameend} \&
  \bibinfo{author}{David \surnamestart Walker\surnameend}
  (\bibinfo{year}{2001}): \emph{\bibinfo{title}{The Pi-Calculus: A Theory of
  Mobile Processes}}.
\newblock \bibinfo{publisher}{Cambridge University Press},
  \doi{10.1017/9781316134924}.

\end{thebibliography}

\newpage
\appendix

\section{Labelled Transition Systems}

\subsection{Asynchronous CCS}
\label{sec:lts-accs}

In asynchronous CCS, the actions are :
\[ \act \eqdef \outc{\hon} \sep \inpc{\hon} \sep \tau \]
Where $\outc{\hon}$ is an output action, $\inpc{\hon}$ an input action, and $\tau$ a silent action. The labelled transition system for asynchronous CCS processes is described in \ref{fig:lts-accs}.
$\outc{\act}$ designate the dual of an action: if $\act = \inpc{\hon}$ then $\outc{\act}= \outc{\hon}$ and if $\act=\outc{\hon}$ then $\outc{\act}=\inpc{\hon}$.

\begin{figure}[h]
  \centering
  \begin{mathpar}
    \inferrule*{\,}{\outc{\hon}\trans{\outc{\hon}} \nil}
    \and
    \inferrule*{\,}{\inpc{\hon}.\proc \trans{\inpc{\hon}} \proc}
    \and
    \inferrule*{\proc \trans{\inpc{\act}} \proc' \and \procB \trans{\outc{\act}} \procB'}{\proc | \procB \trans{\tau} \proc'|\procB'}
    \and
    \inferrule*{\,}{\tau.\proc \trans{\tau} \proc}
    \and
    \inferrule*{\proc \trans{\act} \proc'}{\proc | \procB \trans{\act} \proc' | \procB}
    \and
    \inferrule*{\procB \trans{\act} \procB'}{\proc | \procB \trans{\act} \proc | \procB'}
    \and
    \inferrule*{\proc \trans{\act} \proc'}{\proc + \procB \trans{\act} \proc'}
    \and
    \inferrule*{\procB \trans{\act} \procB'}{\proc + \procB \trans{\act} \procB'}
    \and
    \inferrule*{\proc \trans{\act} \proc'}{ !\proc \trans{\act} \proc' | ! \proc}
    \and
    \inferrule*[right=$\hon \notin \fnames{\act}$]{\proc \trans{\act}\proc'}{\new \hon \proc \trans{\act} \new \hon \proc'}
  \end{mathpar}
  \caption{LTS of Asynchronous CCS}
  \label{fig:lts-accs}
\end{figure}

\subsection{Synchronous CCS with value-passing}
\label{sec:lts-sccs}

In synchronous CCS with value-passing, the actions are :
\[ \act \eqdef \outA{\hon}{\nat}{} \sep \inpA{\hon}{\nat} \sep \tau \]
Where $\outA{\hon}{\nat}{}$ is an output action, $\inpA{\hon}{\nat}$ an input action, and $\tau$ a silent action. The labelled transition system for synchronous CCS with value-passing processes is described in \ref{fig:lts-sccs}.
$\outc{\act}$ designate the dual of an action: if $\act = \inpA{\hon}{\nat}$ then $\outc{\act}= \outA{\hon}{\nat}{}$ and if $\act=\outA{\hon}{\nat}{}$ then $\outc{\act}=\inpA{\hon}{\nat}$.

\begin{figure}[h]
  \centering
  \begin{mathpar}
    \inferrule*{\,}{\out{\hon}{\nat}.\proc\trans{\outA{\hon}{\nat}{}} \proc}
    \and
    \inferrule*{\,}{\inp{\hon}{\natB}.\proc \trans{\inpA{\hon}{\nat}} \proc\{\nat/\natB\}}
    \and
    \inferrule*{\proc \trans{\act} \proc' \and \procB \trans{\outc{\act}} \procB'}{\proc | \procB \trans{\tau} \proc'|\procB'}
    \and
    \inferrule*{\,}{\tau.\proc \trans{\tau} \proc}
    \and
    \inferrule*{\proc \trans{\act} \proc'}{\proc | \procB \trans{\act} \proc' | \procB}
    \and
    \inferrule*{\procB \trans{\act} \procB'}{\proc | \procB \trans{\act} \proc | \procB'}
    \and
    \inferrule*{\proc \trans{\act} \proc'}{\proc + \procB \trans{\act} \proc'}
    \and
    \inferrule*{\procB \trans{\act} \procB'}{\proc + \procB \trans{\act} \procB'}
    \and
    \inferrule*{\proc \trans{\act} \proc'}{ !\proc \trans{\act} \proc' | ! \proc}
    \and
    \inferrule*[right=$\hon \notin \fnames{\act}$]{\proc \trans{\act}\proc'}{\new \hon \proc \trans{\act} \new \hon \proc'}\\
    \inferrule*{\,}{\ite{\nat=\nat}{\proc}{\procB} \trans{\tau} \proc}
    \and
    \inferrule*[right=$\nat \neq \natB$]{\,}{\ite{\nat=\natB}{\proc}{\procB} \trans{\tau} \procB}
  \end{mathpar}  
  \caption{LTS of Synchronous CCS with value-passing}
  \label{fig:lts-sccs}
\end{figure}

\subsection{Asynchronous $\pi$-calculus}
\label{sec:lts-api}

In asynchronous-$\pi$, the actions are :
\[ \act \eqdef \outA{\hon}{\honB}{} \sep \outA{\hon}{}{\honB} \sep \inpA{\hon}{\honB} \sep \tau \]
Where $\outA{\hon}{\honB}{}$ is a free output action, $\outA{\hon}{}{\honB}$ is a bound output action, $\inpA{\hon}{\honB}$ an input action, and $\tau$ a silent action. The labelled transition system for synchronous CCS with value-passing processes is described in \ref{fig:lts-api}.

\begin{figure}[h]
  \centering
  \begin{mathpar}
    \inferrule*{\,}{\out{\hon}{\honB}\trans{\outA{\hon}{\honB}{}} \nil}
    \and
    \inferrule*{\,}{\inp{\hon}{\honB}.\proc \trans{\inpA{\hon}{\honC}} \proc\{\honC/\honB\}}
    \and
    \inferrule*{\proc \trans{\inpA{\hon}{\honB}} \proc' \and \procB \trans{\outA{\hon}{\honB}{}} \procB'}{\proc | \procB \trans{\tau} \proc'|\procB'}
    \and
    \inferrule*{\proc \trans{\outA{\hon}{\honB}{}} \proc' \and \procB \trans{\inpA{\hon}{\honB}} \procB' }{\proc | \procB \trans{\tau} \proc'|\procB'}
    \and
    \inferrule*{\proc \trans{\inpA{\hon}{\honB}} \proc' \and \procB \trans{\outA{\hon}{}{\honB}} \procB'}{\proc | \procB \trans{\tau} \new \honB (\proc'|\procB')}
    \and
    \inferrule*{\proc \trans{\outA{\hon}{}{\honB}} \proc' \and \procB \trans{\inpA{\hon}{\honB}} \procB'}{\proc | \procB \trans{\tau} \new \honB (\proc'|\procB')}
    \and
    \inferrule*{\,}{\tau.\proc \trans{\tau} \proc}
    \and
    \inferrule*{\proc \trans{\act} \proc'}{\proc | \procB \trans{\act} \proc' | \procB}
    \and
    \inferrule*{\procB \trans{\act} \procB'}{\proc | \procB \trans{\act} \proc | \procB'}
    \and
    \inferrule*{\proc \trans{\act} \proc'}{\proc + \procB \trans{\act} \proc'}
    \and
    \inferrule*{\procB \trans{\act} \procB'}{\proc + \procB \trans{\act} \procB'}
    \and
    \inferrule*{\proc \trans{\act} \proc'}{ !\proc \trans{\act} \proc' | ! \proc}
    \and
    \inferrule*[right=$\hon \notin \fnames{\act}$]{\proc \trans{\act}\proc'}{\new \hon \proc \trans{\act} \new \hon \proc'}
    \and
    \inferrule*{\proc \trans{\outA{\hon}{\honB}{}}\proc'}{\new \honB \proc \trans{\outA{\hon}{}{\honB}} \proc'}
    \and
    \inferrule*{\proc \trans{\act} \proc'}{\match{\hon}{\hon}\proc \trans{\act} \proc'}
  \end{mathpar}  
  \caption{LTS of Asynchronous $\pi$-calculus}
  \label{fig:lts-api}
\end{figure}

\subsection{Synchronous $\pi$-calculus}
\label{sec:lts-spi}

In asynchronous-$\pi$, the actions are :
\[ \act \eqdef \outA{\hon}{\nat,\honB}{} \sep \outA{\hon}{\nat}{\honB} \sep \inpA{\hon}{\nat,\honB} \sep \tau \]
Where $\outA{\hon}{\nat,\honB}{}$ is a free output action, $\outA{\hon}{\nat}{\honB}$ is a bound output action, $\inpA{\hon}{\honB}$ an input action, and $\tau$ a silent action. The labelled transition system for synchronous CCS with value-passing processes is described in \ref{fig:lts-spi}.

\begin{figure}[h]
  \centering
  \begin{mathpar}
    \inferrule*{\,}{\out{\hon}{\nat,\honB}.\proc\trans{\outA{\hon}{\nat,\honB}{}} \proc}
    \and
    \inferrule*{\,}{\inp{\hon}{\natB,\honB}.\proc \trans{\inpA{\hon}{\nat,\honC}} \proc\{\nat/\natB, \honC/\honB\}}
    \and
    \inferrule*{\proc \trans{\inpA{\hon}{\nat,\honB}} \proc' \and \procB \trans{\outA{\hon}{\nat,\honB}{}} \procB'}{\proc | \procB \trans{\tau} \proc'|\procB'}
    \and
    \inferrule*{\proc \trans{\outA{\hon}{\nat,\honB}{}} \proc' \and \procB \trans{\inpA{\hon}{\nat,\honB}} \procB' }{\proc | \procB \trans{\tau} \proc'|\procB'}
    \and
    \inferrule*{\proc \trans{\inpA{\hon}{\nat,\honB}} \proc' \and \procB \trans{\outA{\hon}{\nat}{\honB}} \procB'}{\proc | \procB \trans{\tau} \new \honB (\proc'|\procB')}
    \and
    \inferrule*{\proc \trans{\outA{\hon}{\nat}{\honB}} \proc' \and \procB \trans{\inpA{\hon}{\nat,\honB}} \procB'}{\proc | \procB \trans{\tau} \new \honB (\proc'|\procB')}
    \and
    \inferrule*{\,}{\tau.\proc \trans{\tau} \proc}
    \and
    \inferrule*{\proc \trans{\act} \proc'}{\proc | \procB \trans{\act} \proc' | \procB}
    \and
    \inferrule*{\procB \trans{\act} \procB'}{\proc | \procB \trans{\act} \proc | \procB'}
    \and
    \inferrule*{\proc \trans{\act} \proc'}{\proc + \procB \trans{\act} \proc'}
    \and
    \inferrule*{\procB \trans{\act} \procB'}{\proc + \procB \trans{\act} \procB'}
    \and
    \inferrule*{\proc \trans{\act} \proc'}{ !\proc \trans{\act} \proc' | ! \proc}
    \and
    \inferrule*[right=$\hon \notin \fnames{\act}$]{\proc \trans{\act}\proc'}{\new \hon \proc \trans{\act} \new \hon \proc'}
    \and
    \inferrule*{\proc \trans{\outA{\hon}{\nat,\honB}{}}\proc'}{\new \honB \proc \trans{\outA{\hon}{\nat}{\honB}} \proc'}
    \and
    \inferrule*{\proc \trans{\act} \proc'}{\match{\hon}{\hon}\proc \trans{\act} \proc'}
    \and
    \inferrule*{\,}{\ite{\nat=\nat}{\proc}{\procB} \trans{\tau} \proc}
    \and
    \inferrule*[right=$\nat \neq \natB$]{\,}{\ite{\nat=\natB}{\proc}{\procB} \trans{\tau} \procB}
  \end{mathpar}  
  \caption{LTS of Synchronous $\pi$-calculus}
  \label{fig:lts-spi}
\end{figure}

\section{Structural congruence}
\label{sec:str-cong}

Structural congruence is defined similarly for all the calculi we consider; it will only differ on the prefixes available in the calculus.

\emph{Structural congruence}, written $\equiv$ is the smallest equivalence relation that contains $\alpha$-conversion, is preserved by all operators of the calculus
and satisfies the axioms in Figure~\ref{fig:str-cong}.

\begin{figure}[h]
  \centering
  \begin{mathpar}
    \inferrule*{\,}{\proc|\procB \equiv \procB|\proc}
    \and
    \inferrule*{\,}{\proc|\nil \equiv \proc}
    \and
    \inferrule*{\,}{\proc | (\procB | procC) \equiv (\proc | \procB)|\procC}
    \and
    \inferrule*{\,}{\proc+\procB \equiv \procB+\proc}
    \and
    \inferrule*{\,}{\proc+\nil \equiv \proc}
    \and
    \inferrule*{\,}{\proc + (\procB + \procC) \equiv (\proc + \procB) +\procC}
    \and
    \inferrule*{\hon \notin \fnames{\procB}}{\new \hon (\proc | \procB) \equiv \new \hon \proc | \procB}
    \and
    \inferrule*{\,}{\new \hon \new \honB \proc \equiv \new \honB \new \hon \proc}
    \and
    \inferrule*{\,}{!\proc \equiv ! \proc | \proc}
  \end{mathpar}
  \caption{Structural congruence}
  \label{fig:str-cong}
\end{figure}

\section{Proof of Lemma~\ref{lm:api-bisim}}
\label{sec:app-proof-api}
To simplify notations, we fix $w_1,w_2,w_3,w_4$ and do not write them as parameters, e.g. $E(\indC,A)$ designates $E(\indC,A,w_1,w_2,w_3,w_4)$.\\
We start by defining a few processes that we will use as checkpoints of the execution:
\begin{itemize}
\item $R_1 \eqdef \inp{\hoc}{\hov}. \left(
         \begin{array}[h]{rl}
           &\out{\hof}{\hoc}\\
           |& \inpc{\hocB}.\outc{w_3} \\
           |& \inp{\hoc}{\hovB}. (\outc{\hocB} | \inpc{w_3}.(\mathtt{Inp_1} \oplus \mathtt{Inp_2} \oplus \mathtt{Out_1} \oplus \mathtt{Out_2}))
         \end{array}
       \right)$
\item $R_2 \eqdef 
  \inpc{\hocB}.\outc{w_3}| \inp{\hoc}{\hovB}. (\outc{\hocB} | \inpc{w_3}.(\mathtt{Inp_1} \oplus \mathtt{Inp_2} \oplus \mathtt{Out_1} \oplus \mathtt{Out_2}))$
\item $D(A,\indC) \eqdef \new \hofB,\hof,\mathtt{max},\hoc,\hocB,\hocC \left( \mathtt{Main}_\indC | \mathtt{Prov}^\hof_A | \hole  \right)$
\item $C_1(\hon,A,\indC) \eqdef D(A,\indC)\big[R_1 | (\out{\hoc}{\hon} \oplus \mathtt{Test}_\hon)\big]$
\item $T_1(\hon,A,\indC) \eqdef D(A,\indC)\big[R_1 | \mathtt{Test}_\hon\big]$
\item $C_2(\hon,\honB,A,\indC) \eqdef D(A,\indC)\big[R_2[\hon/\hov] | (\out{\hoc}{\hon} \oplus \mathtt{Test}_\hon)\big] $
\item $T_2(\hon,\honB,A,\indC) \eqdef  D(A,\indC)\big[R_2[\hon/\hov] | \mathtt{Test}_\hon\big] $
\item $I_1(\hon,\honB,A,\indC) \eqdef D(A,\indC)\big[\mathtt{Inp_1}[\hon/\hov,\honB/\hovB]\big] $
\item $TI_1(\hon,\honB,A,\indC) \eqdef  D(A,\indC)\big[\outc{\hocC}\big] $
\item $I_2(\hon,\honB,A,\indC) \eqdef D(A,\indC)\big[\mathtt{Inp_2}[\hon/\hov,\honB/\hovB]\big] $
\item $TI_2(\hon,\honB,A,\indC) \eqdef  D(A,\indC)\big[(\outc{w_4} \oplus \outc{\hocC})\big]$
\item $O_1(\hon,\honB,A,\indC) \eqdef D(A,\indC)\big[\mathtt{Out_1}[\hon/\hov,\honB/\hovB]\big]$
\item $TO_1(\hon,\honB,A,\indC) \eqdef D(A,\indC)\big[((\outc{w_4}| \outc{w_4}) \oplus \outc{\hocC})\big]$
\item $TO'_1(\hon,\honB,A,\indC) \eqdef  D(A,\indC)\big[\out{\hon}{\honB}| ((\outc{w_4}| \outc{w_4}) \oplus \outc{\hocC})\big] $
\item $O_2(\hon,\honB,A,\indC) \eqdef D(A,\indC)\big[\mathtt{Out_2}[\hon/\hov,\honB/\hovB]\big]$
\item $TO_2(\hon,\honB,A,\indC) \eqdef D(A,\indC)\big[((\outc{w_4}| \outc{w_4}| \outc{w_4}) \oplus \outc{\hocC})\big]$
\item $TO'_2(\hon,\honB,A,\indC) \eqdef D(A,\indC)\big[\new \hovC( \out{\hon}{\hovC} | ((\outc{w_4}| \outc{w_4}| \outc{w_4}) \oplus \outc{\hocC}))\big]$
\end{itemize}

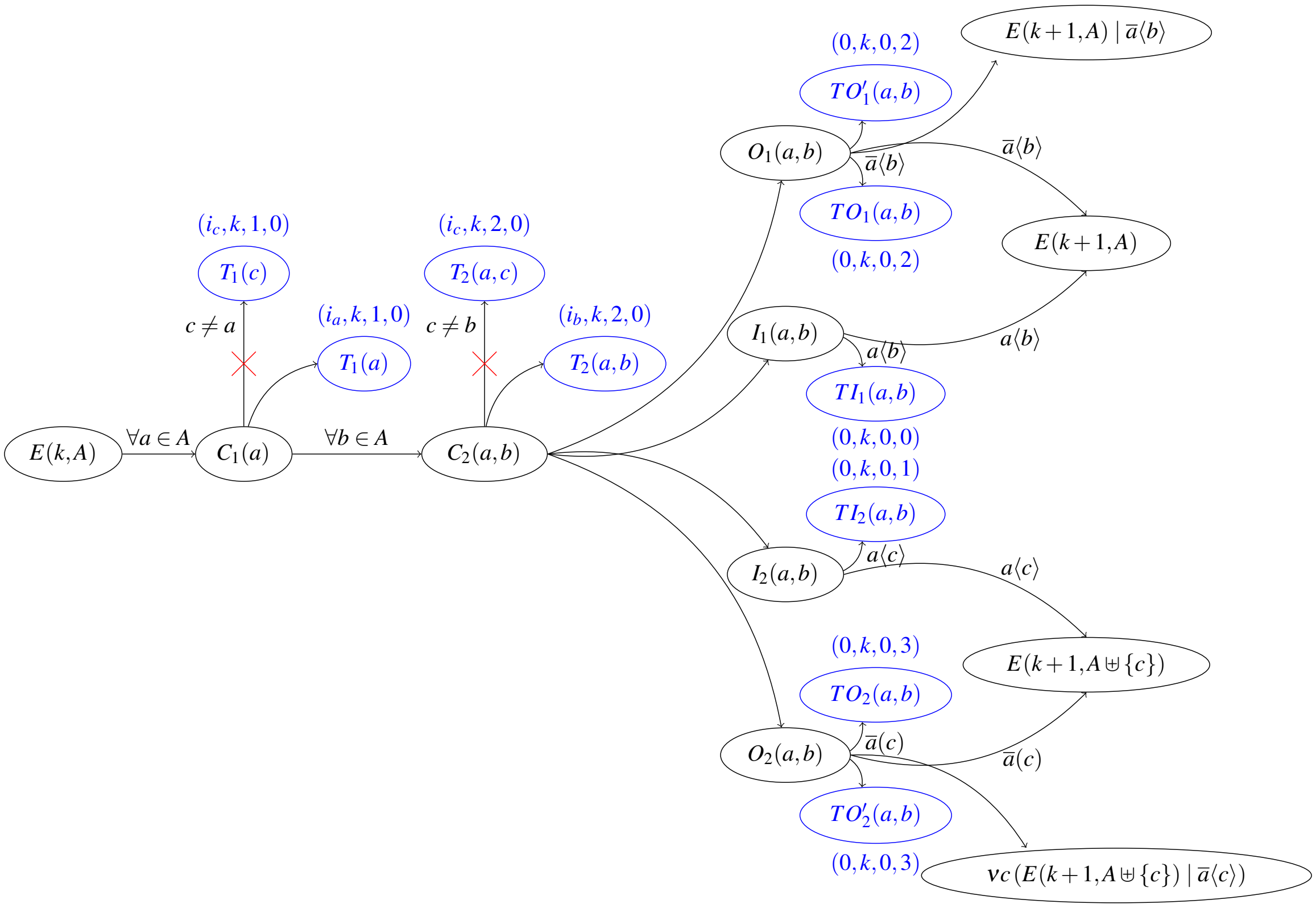
\begin{figure}[h]
  \centering
  \scalebox{.7}{
    \begin{tikzpicture}
      \node (e) at (0,0) [draw, ellipse] {$E (\indC,A) $};
      \node (c1) at (3,0) [draw,ellipse] {$C_1(\hon )$};
      \draw[->] (e) -- node[above] {$\forall \hon \in A$} (c1);
      \node (t1) at (5,1.5) [draw, blue, ellipse] {$T_1(\hon)$};
      \draw (c1) edge[->, bend left] (t1.west);
      \node (t1c) at (3,3) [draw, blue, ellipse] {$T_1(\honC )$};
      \draw[->] (c1) -- node[pos= .8, left] {$\honC \neq \hon$} coordinate (m1) (t1c);
      \draw[red] ($(m1) + (-0.2,-0.2)$) -- ($(m1) + (0.2,0.2)$);
      \draw[red] ($(m1) + (0.2,-0.2)$) -- ($(m1) + (-0.2,0.2)$);
      \node (c2) at (7,0) [draw,ellipse] {$C_2(\hon,\honB )$};
      \draw[->] (c1) -- node[above] {$\forall \honB\in A$} (c2);
      \node (t2) at (9,1.5) [draw, blue, ellipse] {$T_2(\hon,\honB)$};
      \draw (c2) edge[->,bend left] (t2.west);
      \node (t2c) at (7,3) [draw, blue, ellipse] {$T_2(\hon,\honC )$};
      \draw[->] (c2) -- node[pos=.8, left] {$\honC \neq \honB$} coordinate (m2) (t2c);
      \draw[red] ($(m2) + (-0.2,-0.2)$) -- ($(m2) + (0.2,0.2)$);
      \draw[red] ($(m2) + (0.2,-0.2)$) -- ($(m2) + (-0.2,0.2)$);
      \node (i1) at (12,2) [draw,ellipse] {$I_1(\hon,\honB)$};
      \node (ti1) at (13.5,1) [draw, blue, ellipse] {$TI_1(\hon,\honB)$};
      \node (i2) at (12,-2) [draw,ellipse] {$I_2(\hon,\honB )$};
      \node (ti2) at (13.5,-1) [draw, blue,  ellipse] {$TI_2(\hon,\honB)$};
      \node (o1) at (12,5) [draw,ellipse] {$O_1(\hon,\honB )$};
      \node (to1) at (13.5,4) [draw, blue, ellipse] {$TO_1(\hon,\honB)$};
      \node (to1') at (13.5,6) [draw, blue, ellipse] {$TO_1'(\hon,\honB)$};
      \node (o2) at (12,-5) [draw,ellipse] {$O_2(\hon,\honB)$};
      \node (to2) at (13.5,-4) [draw, blue, ellipse] {$TO_2(\hon,\honB)$};
      \node (to2') at (13.5,-6) [draw, blue, ellipse] {$TO_2'(\hon,\honB)$};
      \draw (c2.east) edge[->,bend right] (i1);
      \draw (c2.east) edge[->,bend left] (i2);
      \draw (c2.east) edge[->, bend right] (o1);
      \draw (c2.east) edge[->,bend left] (o2);
      \draw (i1) edge[->, bend left]  node[pos=.6, right] {$\inpA{\hon}{\honB}$} (ti1);
      \draw (i2) edge[->, bend right] node[pos=.6, right] {$\inpA{\hon}{\honC}$} (ti2);
      \draw (o1) edge[->, bend right] (to1');
      \draw (o1) edge[->, bend left] node[pos=.3, right] {$\outA{\hon}{\honB}{}$} (to1);
      \draw (o2) edge[->, bend left] (to2');
      \draw (o2) edge[->, bend right] node[pos=.3, right] {$\outA{\hon}{}{\honC}$} (to2);
      \node (e1) at (17,3.5) [draw, ellipse] {$E(\indC+1,A)$};
      \node (e1') at (17,7) [draw, ellipse] {$E(\indC+1,A)| \out{\hon}{\honB}$};
      \node (e2) at (17,-3.5) [draw, ellipse] {$E(\indC+1,A\uplus \{\honC\})$};
      \node (e2') at (17.5,-7) [draw, ellipse] {$\nu \honC \left(E(\indC+1,A\uplus \{\honC\})| \out{\hon}{\honC} \right)$};
      \draw (o1.east) edge[->, bend left] node[pos=.7, above] {$\outA{\hon}{\honB}{}$} (e1.north);
      \draw (i1.east) edge[->, bend right] node[pos=.7, below] {$\inpA{\hon}{\honB}$} (e1.south);
      \draw (i2.east) edge[->, bend left] node[pos=.7, above] {$\inpA{\hon}{\honC}$} (e2.north);
      \draw (o2.east) edge[->, bend right] node[pos= .7, below] {$\outA{\hon}{}{\honC}$} (e2.south);
      \draw (o1.east) edge[->,bend right] ($(e1'.south)+(-1.5,0)$);
      \draw (o2.east) edge[->,bend left] ($(e2'.north)+(-1.5,0)$);
      \node[blue, above= .01cm of t1] (t1b) {$(\ind_\hon,\indC,1,0)$};
      \node[blue, above= .01cm of t1c] (t1cb) {$(\ind_\honC,\indC,1,0)$};
      \node[blue, above= .01cm of t2] (t2b) {$(\ind_\honB,\indC,2,0)$};
      \node[blue, above= .01cm of t2c] (t2cb) {$(\ind_\honC,\indC,2,0)$};
      \node[blue, above= .01cm of to1'] (to1b') {$(0,\indC,0,2)$};
      \node[blue, below= .01cm of to1] (to1b) {$(0,\indC,0,2)$};
      \node[blue, below= -.05cm of ti1] (ti1b) {$(0,\indC,0,0)$};
      \node[blue, above= -.05cm of ti2] (ti2b) {$(0,\indC,0,1)$};
      \node[blue, below= .01cm of to2'] (to2b') {$(0,\indC,0,3)$};
      \node[blue, above= .01cm of to2] (to2b) {$(0,\indC,0,3)$};
    \end{tikzpicture}
  }  
  \caption{Execution of the universal context}
  \label{fig:exec-ctx}
\end{figure}

We represent the transitions between the different checkpoints in Figure~\ref{fig:exec-ctx}. The nodes in \textcolor{blue}{blue} have a name starting with a $T$: they are testing states, and are decorated with their maximal weighted barbs over $w_1,w_2,w_3,w_4$. For instance, if the $\ind$-th component ($\ind \in \{1,2,3,4\}$) for state $T$ is $\indB$ it means that $\wbarb{T}{w_\ind}{\indB}$ and $\nwbarb{T}{w_\ind}{\indB +1}$.
Some reduction steps are not represented but each of them reduces deterministically with $\tau$ actions to one checkpoint, the corresponding states are therefore bisimilar.\\
With the same idea as in the proof of Lemma~\ref{lm:accs-bisim}, we chose an execution of the context for each case of action performed by the processes and use the test states to ensure the other context follows the same execution. The executions of the context when $\proc \Trans{\act} \proc'$ are as follows :

\begin{itemize}
\item $\act = \inpA{\hon}{\honB}$ with $\honB\in A$
  \[ E(\indC,A) \Trans{} C_1(\hon) \Trans{} C_2(\hon,\honB) \Trans{} O_1(\hon,\honB) \Trans{\outA{\hon}{\honB}{}} E(\indC+1,A)\]
\item $\act = \inpA{\hon}{\honC}$ with $\honC\notin A$
  \[ E(\indC,A) \Trans{} C_1(\hon) \Trans{} C_2(\hon,\hon) \Trans{} O_2(\hon,\hon) \Trans{\outA{\hon}{}{\honC}} E(\indC+1, A\uplus \{\honC\}) \]
\item $\act = \outA{\hon}{\honB}{}$
  \[ E(\indC, A) \Trans{} C_1(\hon) \Trans{} C_2(\hon,\honB) \Trans{} I_1(\hon,\honB) \Trans{\inpA{\hon}{\honB}} E(\indC+1,A)\]
\item $\act = \outA{\hon}{}{\honC}$
  \[ E(\indC, A) \Trans{} C_1(\hon) \Trans{} C_2 (\hon,\hon) \Trans{} I_2(\hon,\honC) \Trans{\inpA{\hon}{\honC}} E(\indC+1,A\uplus \{\honC\})\]
\end{itemize}

The arguments relying on using test states are very similar to the ones in the proof for asynchronous CCS, we only detail the case for the reduction $E(\indC,A) \Trans{} C_1 (\hon)$ which starts the sequence of reductions in the four cases above:\\
$\proc| E(\indC,A) \wbarbeq \procB| E(\indC,A)$ and $\proc| E(\indC,A) \Trans{} \proc | C_1(\hon)$ therefore there exists $\procC$ such that $\procB | E(\indC,A) \Trans{} \procC$ and $\proc | C_1(\hon) \wbarbeq \procC$.\\
Therefore we have that there exist names $\tilde{\honB}$, processes $\procB',C'$ and a traces $t_1,t_1'$ such that $\procB \Trans{t_1} \procB'$, $E(\indC,A) \Trans{t_1'} C'$, $\procC = \new \tilde{\honB} (\procB' |C')$ and $t_1$ and $t_1'$ are dual.\\
$C_1(\hon) \Trans{} T_1(\hon)$ therefore $\proc | C_1(\hon) \Trans{} \proc | T_1(\hon)$ and thus there exists $\procC'$ such that $\procC \Trans{} \procC'$ and $\proc | T_1(\hon) \wbarbeq \procC'$.\\
As before we have that there exist names $\tilde{\honC}$, processes $\procB'',C''$ and a traces $t_2,t_2'$ such that $\procB' \Trans{t_2} \procB''$, $C' \Trans{t'_2} C''$, $\procC' = \new \tilde{\honC} (\procB'' |C'')$ and $t_2$ and $t_2'$ are dual.\\
We have that  $\nwbarb{T_1(\hon)}{w_2}{\indC+1}$
therefore  $\nwbarb{C''}{w_2}{\indC+1}$
and therefore $t_1'\cdot t_2' = \widehat{\tau}$ (by definition of $E(\indC,A)$) and therefore $t_1 = t_2 = t_1' = t_2' = \widehat{\tau}$.\\
Moreover $\wbarb{T_1(\hon)}{w_1}{\ind_\hon}$, $\nwbarb{T_1(\hon)}{w_1}{\ind_\hon+1}$, $\wbarb{T_1(\hon)}{w_3}{1}$ and $\nwbarb{T_1(\hon)}{w_3}{2}$, therefore, as $w_1\notin \fnames{\procB''}$, we have that $\wbarb{C''}{w_1}{\ind_\hon}$, $\nwbarb{C''}{w_1}{\ind_\hon+1}$, $\wbarb{C''}{w_3}{1}$ and $\nwbarb{C'}{w_3}{2}$. All of these weighted barbs give us that $C''= T_1(\hon)$.\\
There are three cases for $C'$:
\begin{itemize}
\item $C' = E(\indC,A)$, in this case, if there exists $\honB\in A$ such that $\hon \neq \honB$ then $C'\Trans{} T(\honB)$ and $\wbarb{T(\honB)}{w_1}{\ind_\honB}$ and $\nwbarb{T(\honB)}{w_1}{\ind_\honB+1}$ which cannot be matched by $P|C_1(\hon)$. If $A= \{\hon\}$ therefore $C' \Trans{} C_1(\hon)$ deterministically and the next case can be applied.
\item $C'\Trans{} C_1(\hon)$ deterministically (for instance $C'\not\Trans{} C_1(\honB)$ for any $\honB\neq \hon$). In this case we have $C' \bisim C_1(\hon)$ which is sufficient to resume the execution.
\item $C'= T_1(\hon)$, we have $\wbarb{C_1(\hon)}{w_3}{2}$ which cannot be matched by $\procB'| C'$.
\end{itemize}

\end{document}